\documentclass[aps,showpacs,pra,reprint,superscriptaddress,preprintnumbers,amsmath,amssymb,twocolumn,longbibliography,footinbib]{revtex4-2}

\usepackage[utf8]{inputenc}
\usepackage[T1]{fontenc}
\usepackage{graphicx}
\usepackage{dcolumn}
\usepackage{appendix}
\usepackage{amsmath}
\usepackage{bm}
\usepackage[dvipsnames]{xcolor}
\usepackage{multirow}
\usepackage{lipsum}
\usepackage{tikz}
\usepackage{float}
\usepackage{dirtytalk}

\usepackage{subfigure}
\usepackage{bbm}
\usepackage{enumerate}
\usepackage{booktabs}

\usepackage[
bookmarks=true,
colorlinks,
linkcolor=blue,
urlcolor=blue,
citecolor=black,
plainpages=false,
pdfpagelabels,
final,
breaklinks=true
]{hyperref}

\usepackage{graphicx}
\graphicspath{ {./figures/} }

\usepackage{titlesec}

\usepackage{array}

\usepackage{physics}

\begin{document}
\allowdisplaybreaks

\title{Fermi liquid theory of intraband high harmonic generation}

\author{Lewis Ross}
\email{lewis.ross.21@ucl.ac.uk}
\affiliation{Department of Physics and Astronomy, University College London, Gower Street, London WC1E 6BT, UK}

\author{Javier Rivera Dean}
\affiliation{Department of Physics and Astronomy, University College London, Gower Street, London WC1E 6BT, UK}

\author{Philipp Stammer}
\affiliation{ICFO – Institut de Ciencies Fotoniques, The Barcelona Institute of Science and Technology, 08860 Castelldefels (Barcelona)}
\affiliation{Atominstitut, Technische Universität Wien, 1020 Vienna, Austria}

\author{Carla Figueira De Morisson Faria}
\affiliation{Department of Physics and Astronomy, University College London, Gower Street, London WC1E 6BT, UK}

\begin{abstract}
	In this work we model the electron dynamics which produce high harmonic generation (HHG) in solids using the well established theories of Fermi gases and Fermi liquids within the tight binding model on the square lattice. This enables us to form a quasi-analytical theory of HHG in square lattice solids whose electron dynamics are described by the theory of Fermi gases and liquids such as in non-superconducting metals and heavy fermion materials at sufficiently low temperatures. We find that the Fermi liquid model produces an extended HHG spectrum, a multi-plateau structure which becomes enhanced by increased peak electric field, and a recession in the spectrum as the strength of repulsive electron-electron (e-e) interactions is varied. We derive analytic cutoff laws, and analytically explain the multi-plateau structure, the harmonic recession and the effects of temperature and laser orientation.
\end{abstract}
	
\maketitle

\section{INTRODUCTION}

High-harmonic generation (HHG) is a highly nonlinear optical process where a system irradiated by intense laser light emits radiation at frequencies of integer multiples of the laser frequency.~First observed in atomic gases~\cite{burnett_harmonic_2008,mcpherson_studies_1987,ferray_multiple-harmonic_1988}, HHG has been extensively studied in a wide variety of solid-state systems~\cite{ref1,goulielmakis_high_2022}, ranging from semiconductors \cite{ref4,ref5,ref6,ref7,ref8} and dielectrics \cite{ref9,ref10} to more complex systems such as monolayer materials \cite{ref12,ref13,ref14,ref15}, nanostructures \cite{ref16,ref17,ref18}, topological insulators \cite{ref21,ref22} and strongly-correlated materials~\cite{silva_high-harmonic_2018,alcala_high-harmonic_2022}.~This versatility has further widened the applicability of solid-state HHG with promising applications for new compact attosecond light source technologies \cite{ref9,ref10,ref16,ref17,ref18}, as well as novel ultrafast spectroscopy methods capable of probing band structures~\cite{ref23,ref24} and e-e correlations~\cite{Zong2023EmergingUT,silva_high-harmonic_2018,alcala_high-harmonic_2022,Hansen2022Correlation}. In this regard, Landau's theory of Fermi liquids has been instrumental for investigations into the effects of e-e correlations and has been used for modelling a large range of materials such as $f$-electron metals~\cite{yamada2004electron,PhysRevB.77.125118,knafo2021magnetismheavyfelectronmetals} and semiconductors~\cite{PhysRevB.75.115425,Drummond2013,Manyala2008Doping}, with Fermi gases also providing a way to investigate solid state systems in which the effects of e-e interactions are negligible~\cite{tavkhelidze2007fermi,Vishik2026Experimental,dosSantos2025Fermi,Gotze1979}.~However, to the best of our knowledge neither Fermi liquid nor Fermi gas theory have been applied to solid-state HHG.


The theory of Fermi gases is an idealised model of non-interacting fermions that has been used to explain the degeneracy pressure in neutron stars as well as the properties of electrons in semiconductors~\cite{pathria2011statistical,kittel2005introduction}. Landau's theory of Fermi liquids improves the idealised Fermi gas model and additionally considers the effect of repulsive interactions, being instrumental in the description of strongly correlated materials such as for modelling conduction electrons in non-superconducting metals~\cite{phillips2008advanced}, heavy fermions materials~\cite{yamada2004electron,PhysRevB.77.125118,knafo2021magnetismheavyfelectronmetals} and liquid Helium-3~\cite{Schulz1995FermiLiquids}, however it breaks down in one-dimensional systems where the theory of Tomonaga-Luttinger liquids is required instead~\cite{ref55}.~Yet, Fermi liquid theory has been proven to accurately describe solid-state properties such as the low temperature specific heat, electrical resistivity and spin susceptibility, to name a few~\cite{baym1991landau}, while allowing one to gain insights about the physics underlying their behaviour.~The system of fermions considered in this work are the electrons in our solid-state square lattice material, from which HHG takes place, however this model is sufficiently general such that it could be extended for an arbitrary lattice.

In this work, we study the process of HHG in a square lattice of fermions generally described by Landau's theory of Fermi liquids, such that by turning on and off the interactions between electrons, thereby switching between a Fermi liquid and a Fermi gas, we are able to understand the consequences e-e correlations have on the properties of the emitted harmonic radiation.~For our Fermi gas system we derive an analytic cutoff law and numerically demonstrate its dependence on the laser orientation and lattice parameters. By switching e-e interactions on, hence using Fermi liquid theory, we find that the HHG spectrum gets significantly extended compared with the non-interacting Fermi gas, acquiring, for large enough field strengths a multiple plateau structure where the number of plateaus increases with the number of e-e scattering events. Finally, our results show the existence of a recession of the spectra as the strength of interactions is increased into a strongly interacting regime and the non-interacting (Fermi gas) contribution to the current becomes suppressed.

\section{BACKGROUND THEORY}

\begin{figure}[!htb]
\centering
\includegraphics[width=1\linewidth]{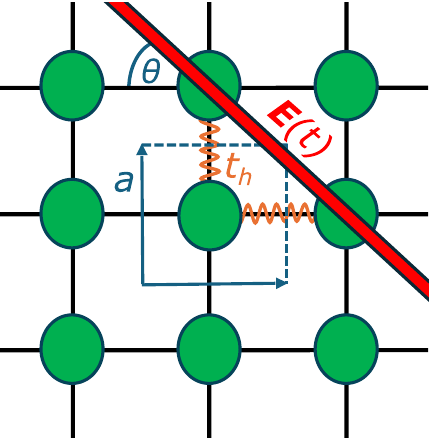}
\caption{System schematic showing the square lattice geometry with unit vectors $a$, laser angle $\theta$ (where laser orientation refers to the angle the laser makes with the bonds), hopping parameter $t_h$ and the bonds summed over in the tight-binding model marked in orange (consistent with the primitive unit cell). In our setup, the laser field $E(t)$ spans the entire 2-dimensional lattice and not across only two sites as our cartoon figure may suggest.}
\label{fig:lattice_and_scattering_vertical}
\end{figure}
	

To describe the interaction of the laser field with our fermionic system we consider a tight-binding model, which assumes that electrons are tightly bound to their parent atoms, with bands emerging from the overlap of electronic wavefunctions on adjacent sites.~The Hamiltonian in second quantization form is given by
\begin{align}\label{Eq:Hamiltonian}
    \hat{H}_0 = -t_h\sum_{\langle ij\rangle} \left[ \hat{c}_{i}^\dagger(\mathbf{r}) \hat{c}_{j}(\mathbf{r}) + \hat{c}_{j}^\dagger(\mathbf{r}) \hat{c}_{i}(\mathbf{r}) \right]
    -\mu \sum_{i}\hat{c}^\dagger_{i}(\mathbf{r})\hat{c}_{i}(\mathbf{r}),
\end{align}
where $\hat{c}_i(\mathbf{r})$ and $\hat{c}_i^\dagger(\mathbf{r})$ annihilate and create, respectively, a spinless fermion at site $i$.~Here, electrons are allowed to hop from one site to the adjacent with amplitude $t_h$, where $\langle ij\rangle$ denotes the sum over all nearest neighbour sites (orange curly lines in Fig.~\ref{fig:lattice_and_scattering_vertical}), and $\mu$ the chemical potential controlling the filling.~All lattice energy parameters are written in terms of the hopping parameter ($t_{h}$) and all other parameters are written in atomic units (a.u.).~As written, Eq.~\eqref{Eq:Hamiltonian} represents a Fermi gas model, with the transition to a Fermi liquid like model introduced through a mean-field interaction term~\cite{giuliani2005quantum}
\begin{align}
\hat{H}_{\text{int}} = U \sum_i \hat{c}_i^\dagger(\mathbf{r}) \hat{c}_i(\mathbf{r})\sum_{j\neq i} \langle \hat{c}_j^\dagger(\mathbf{r}) \hat{c}_j(\mathbf{r})\rangle,
\end{align}
where $U$ sets the interaction strength.~The inclusion of a Fermi liquid type scattering [Eq.~\eqref{eq:scattering rate}], which makes the electronic excitations decay over a finite time that depends on the interaction strength and temperature $T$, is given by
\begin{align}
    \Gamma_{\mathbf{k}}(U,T)=\gamma_0[(\epsilon(\mathbf{k})-\epsilon_F)^2+(\pi T)^2],
    \label{eq:scattering rate}
\end{align}
where $\gamma_0$ is defined as $4U^2$~\cite{Abrikosov:107441,CavigliaFermiLiquid} and $\epsilon_F$ is the Fermi energy.~Therefore, setting $U/t_h=0$ recovers the Fermi gas model.

In this work, we consider the electrons arranged on a two-dimensional square lattice with lattice constant $a$ [Fig.~\ref{fig:lattice_and_scattering_vertical}] which, in the Fermi gas model, has a single energy band~\cite{tong_aqm_band_structure}
\begin{equation}\label{Eq:band}
    \epsilon(\mathbf{k}) = -2t_h\big[\!\cos{(k_xa)} + \cos{(k_ya)}\big] - \mu,
\end{equation}
such that the effect of the mean field interaction Hamiltonian is the addition of a term $\sum_{\textbf{k}}U \langle \hat{c}_\textbf{k}^\dagger \hat{c}_\textbf{k}\rangle$ to the bandstructure (Eq.~\eqref{Eq:band}) which may be derived by Fourier transforming into reciprocal space.~The coupling to a strong driving field with vector potential $\textbf{A}(t)$, taken as spatially uniform under the dipole approximation, is introduced through the Peierls substitution which effectively shifts the crystal momentum in reciprocal space as $\textbf{k}\rightarrow\textbf{k}+\textbf{A}(t)$ \cite{Kemper_2013,Murakami2017HighHarmonicGI}.~Thus, due to the single band energy structure intrinsic to our square lattice, the only dynamical contribution from which high-order harmonics can be generated is by means of intraband dynamics~\cite{ref36,Ghimire_2026}. In such dynamics the Bloch oscillations of the carrier along the band cause the emission of radiation. From the semiconductor Bloch equations, the intraband current takes the form~\cite{ref34}
\begin{equation}
    \mathbf{J}(t) = -\int_{1BZ}\frac{\dd^2\mathbf{k}}{(2\pi)^2}\rho(\mathbf{k},t)\nabla_{\mathbf{k}}\epsilon(\mathbf{k}+\mathbf{A}(t))
\end{equation}
where $\rho(\mathbf{k},t)$ is the electron distribution function and $1BZ$ represents the first Brillouin zone. Then, the resulting HHG spectrum is obtained as the Fourier transform of this intraband current~\cite{ref34}
\begin{equation}
    \text{HHG}(\omega) = \omega^2|\text{FT}[J_{\text{intra}}(t)]|^2.
\end{equation}

As for the ground state, this is dictated by the Pauli principle, which states that two fermions cannot occupy the same momentum state so the ground state of $N$ fermions is therefore obtained by filling momentum states of increasing energy, i.e., filling the Fermi sea \cite{Dupuis2023FieldTheory}.
These states are filled up to the Fermi momentum $k_F$, which corresponds to the Fermi energy
\begin{align}
    \epsilon_F = \frac{k_F^2}{2}.
\end{align}
The chemical potential determines the initial level of filling in the bands before the laser is turned on and before scattering events in the Fermi liquid can take place.~Consequently, in thermal equilibrium at temperature $T$, the initial occupation of each single-particle state is given by the Fermi-Dirac distribution $\rho(\vb{k},0) = [\text{exp}(\epsilon(\vb{k})/(k_B T)+1]^{-1}$, with $k_B$ Boltzmann's constant. The theory of Fermi gases considers a cloud of non-interacting fermions whereas Landau's theory of Fermi liquids considers quasiparticles and quasiholes instead of bare particles as a method to facilitate the inclusion of repulsive interactions \cite{landau1957theory}.~A quasiparticle represents a fermion dressed by a cloud of interactions with an effective mass which parametrises how these interactions renormalise the particle's velocity and density of states. 

\section{RESULTS}

\subsection{Fermi gas spectra}
\begin{figure*}[!htbp]
\centering
\includegraphics[width=1\linewidth]{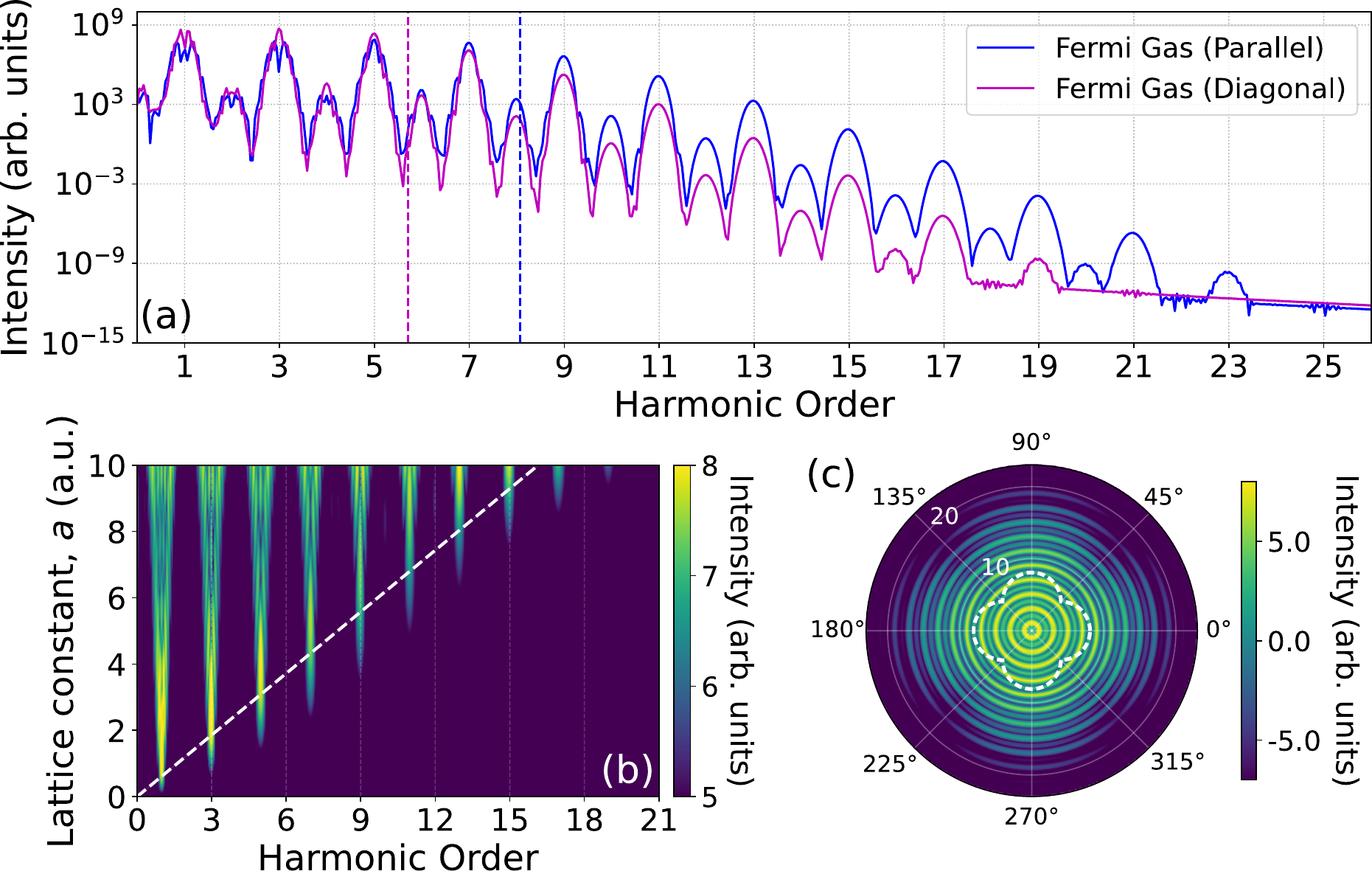}
\caption{Comparison of the HHG spectra from a Fermi gas showing effects of lattice constant, and laser orientation angles. Panel (a) shows the HHG spectra for light oriented diagonal ($\theta = \pi/4$) and parallel ($\theta = 0$) to the lattice bonds with weak intensity even harmonics arising due to the pulsed nature of the drive~\cite{Moiseyev2015}. The predicted cutoff laws for the parallel and diagonal case are plotted as blue and magenta dashed lines respectively in panel (a). Panels (b) and (c) plot the dependence of the HHG spectra on the electric field amplitude and the angle at which the laser makes with the lattice bonds respectively. The derived cutoff law (Eq.~\eqref{Eq:cutoff:FG}) is plotted on panels (b) and (c) as a white dashed line.~Here, we have used a sine squared driving laser of 18 optical cycles of duration, with $\omega = 0.114$ a.u. and $E_0 = 0.184$ a.u., $a = 5$ a.u., $\mu/t_h=0$, $T/t_h=0.75$.}
\label{fig:fermi_gas_4panel}
\end{figure*}

In a Fermi gas ($U/t_h=0$), electrons are delocalized over the lattice and do not interact with each other where, at half-filling, the band is half occupied with one electron per two lattice sites.~The dynamics are then fully determined by the driving field $\textbf{A}(t)$ which, in reciprocal space, rigidly shifts the Fermi sea so that electrons coherently oscillate through the Brillouin zone~\cite{Bloch1929} with a velocity determined by the band dispersion relation~[Eq.~\eqref{Eq:band}].~Because the dispersion is non-parabolic, this intraband motion produces a nonlinear current and hence harmonic radiation, with the plateau and cutoff structure characteristic of HHG~\cite{Yang2026,Yue2022}, as observed in Fig.~\ref{fig:fermi_gas_4panel}~(a). In this case, the cutoff is set by the maximum instantaneous Bloch frequency reached at the peak of the field which, for a linearly polarized field forming an angle $\theta$ with the lattice axis~[Fig.~\ref{fig:lattice_and_scattering_vertical}] and under same excitation conditions, is maximum when the polarization is parallel to the lattice axis $(\theta = 0)$ [Fig.~\ref{fig:fermi_gas_4panel}~(a), blue curve], and minimum when it is along the diagonal $(\theta = \pi/4)$ [Fig.~\ref{fig:fermi_gas_4panel}~(a), violet curve]. More explicitly, we find the cutoff law (see Appendix~\ref{fermi gas cutoff law})
\begin{align}\label{Eq:cutoff:FG}
    n_{\text{FG}} = \frac{E_0 a}{\omega}\cos{(\theta)},\text{ } 0\le\theta\le45^{\circ}
\end{align}
where $a$ is the lattice constant, $E_0$ the driving laser peak intensity, and $\omega$ the driving laser frequency and it shows a linear scaling with the field strength in agreement with Refs.~\cite{ref4,Ghimire_2014}. 

Figure~\ref{fig:fermi_gas_4panel}~(b) and (c) show this dependence more clearly, displaying the HHG spectra of our Fermi gas as a function of the lattice constant $a$ for fixed $\theta = 0$ in panel (b), and as a function of $\theta$ for fixed $a=5$ a.u. in panel (c), where in both cases the white dashed line marks the cutoff law in Eq.~\eqref{Eq:cutoff:FG}.~Consistent with the lattice inversion symmetry and the half-period symmetry of the driving laser field, the spectrum is dominated by odd harmonic orders, with weak even orders arising due to the pulsed nature of the drive \cite{Moiseyev2015}.~The harmonic plateau extends up to the cutoff, which grows linearly with $a$~\cite{ref38,ref39} [Fig.~\ref{fig:fermi_gas_4panel}~(b)], yet its behaviour also depends on $\theta$~[Fig.~\ref{fig:fermi_gas_4panel}~(c)].~Because hopping only occurs along the lattice bonds, each axis responds only to its own projection of the field, and the cutoff is set by the larger one.~It is therefore largest when the field is aligned with a lattice axis and smallest along the diagonal, which, together with the $C_4$ symmetry of the squared lattice, produces the four-fold pattern in panel (c).

\subsection{Fermi liquid spectra}

\begin{figure*}[!htbp]
\centering
\includegraphics[width=1\linewidth]{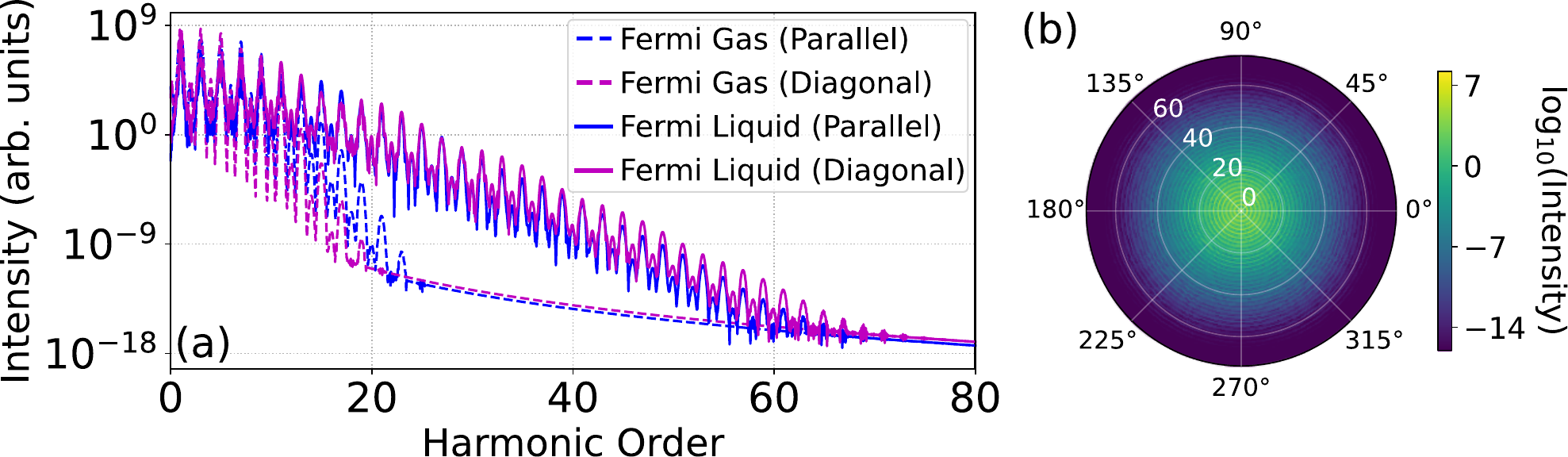}
\caption{HHG spectra from a Fermi liquid. Panel (a) shows a comparison of the HHG spectra in the Fermi gas and Fermi liquid model, showing the dependencies of the harmonic spectra on laser orientation on the lattice. Panel (b) displays the effect of laser orientation in the Fermi liquid model. In all cases, the same parameters as those in Fig.~\ref{fig:fermi_gas_4panel} have been used, with the interaction strength $U/t_h = 8.7\times 10^{-3}$.
}
\label{fig:fermi_spectra_fullpage}
\end{figure*}

Having understood the properties of the HHG emission for the Fermi gas phase, we now turn to the Fermi liquid model ($U\neq 0$) where e-e interactions give rise to scattering processes. In contrast to the Fermi gas, where each Bloch state evolves independently, the interaction dresses the effective band to make the occupation of each $\mathbf{k}$ time-dependent and the distribution evolves according to the transport equation~\cite{Iotti2017Wigner}
\begin{align}
    \frac{\partial \rho(\mathbf{k},t)}{\partial t} &= \Gamma_{\mathbf{k}+\mathbf{A}(t)}(U,T) \left( \rho(\mathbf{k},t) - \rho_{\text{eq}}(\mathbf{k},t) \right)
    \label{transport equation}
    \\
    \rho_{\text{eq}}(\mathbf{k},t) &= n_F\left(\epsilon(\mathbf{k}+\mathbf{A}(t))+Un)\right)
\end{align}
where $\Gamma_{\textbf{k}}(U,T)$ is the scattering rate and $\rho_{\mathrm{eq}}(\mathbf{k},t)$ is the instantaneous equilibrium distribution function.~We note that this equation is obtained under the relaxation time approximation (RTA)~\cite{Iotti2017Wigner}, which in general does not conserve particle number, even though the Hamiltonian does. To account for this, we employ a particle-conserving form of the RTA in which the chemical potential is adjusted at each time step so $\sum_{\vb{k}}\rho(\vb{k},t) = n$~\cite{Etzkorn1982} (see Appendix~\ref{App:particle:conserving} for details).

Figure~\ref{fig:fermi_spectra_fullpage}~(a) compares the HHG spectra obtained from a Fermi liquid (solid lines) and the equivalent (all parameters kept the same) Fermi gas (dashed lines) when driven by a parallelly and diagonally oriented laser field. As observed, the introduction of e-e interactions in the Fermi liquid spectra results in an extension of the HHG cutoff, located around the 9th harmonic order for the Fermi gas while at around the 15th harmonic order for the Fermi liquid. Therefore, the inclusion of interactions extends the harmonic spectrum to higher energies. Since the band fixes electron energies, the effect must come from scattering processes introduced by interactions that redistribute the electron population in time, enabling recombination from regions of larger separation in reciprocal space.~The repulsive interactions considered give electrons a pathway to achieve higher energies through scattering with other electrons. The effect is that interactions increase the maximum possible energy of an electron in the system meaning larger currents and hence higher energy harmonics can be created.~Figure~\ref{fig:fermi_spectra_fullpage}~(b) shows a polar plot of the HHG spectrum for different orientations of the laser.~In contrast to the equivalent Fermi gas plot [Fig~\ref{fig:fermi_gas_4panel}~(c)], high harmonic emission is not suppressed when the laser points diagonally across the lattice (see Sec.~\ref{sec:angular emission patterns} for details). In what follows, we analyse how the inclusion of interactions modifies the emitted harmonic radiation beyond the cutoff extension.

\begin{figure*}[!htbp]
\centering
\includegraphics[width=1\linewidth]{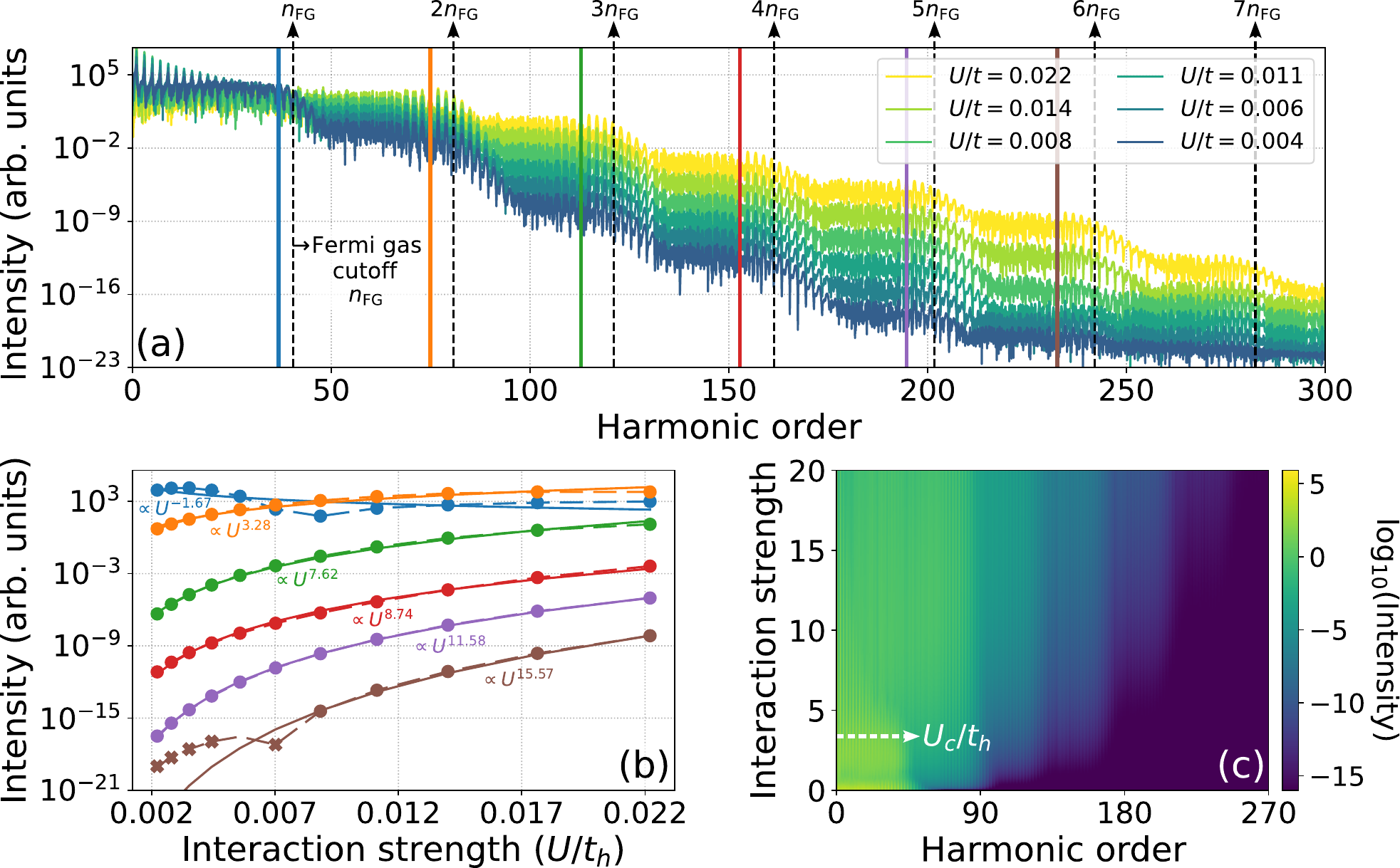}
\caption{HHG spectra from a Fermi liquid at stronger field amplitudes than in Figs.~\ref{fig:fermi_gas_4panel} and \ref{fig:fermi_spectra_fullpage}. Panel (a) shows the HHG spectrum at several interaction strengths, displaying the the emergence of distinct plateau structures. The number of plateaus in this panel is well described by the empirically derived saddle point equation in Appendix~\ref{spe}. At each vertical solid line, the obtained intensities are plotted in panel (b) as a function of $U/t_h$ (dashed line) with matching colors, where the solid curves show the fit to $nU^p$ where $n$ and $p$ are numerical parameters to be determined. Here, points with circular markers represent the points taken into account for the fitting, while crossed markers have not been considered as they lie within the limit of numerical precision. Panel (c) shows the HHG spectra produced as the interaction strength is increased using a parallelly oriented laser direction across the lattice, where the white dashed line shows the critical value of the interaction strength ($U_c/t_h\approx3.375$) where the interaction and hopping energies are equal. In order to compute this, the hopping parameter was scaled down by a factor of $10$ to avoid an exponential blow up and then scaled back up at the end. In all panels, the electric field strength has been set to $E_0 = 0.92$ a.u., five times larger than in Figs.~\ref{fig:fermi_gas_4panel} and \ref{fig:fermi_spectra_fullpage}, while all other parameters have been fixed to the same values, except in panel (c) where the temperature was increased to $T/t_h=1.25$.}
\label{fig:fermi_high_field_column}
\end{figure*}

\subsubsection{Multi-plateau structure in the harmonic spectra for the Fermi liquid}
When the electric field amplitude is increased beyond the values used in Figs.~\ref{fig:fermi_gas_4panel} and \ref{fig:fermi_spectra_fullpage}, the HHG spectra of the Fermi liquid develops a multi-plateau structure.~This is shown in Fig.~\ref{fig:fermi_high_field_column}~(a), which displays the HHG spectra for several values of the interaction strength $U/t_h$ for a fixed electric field strength $E_0 = 0.92$ a.u.~As observed, the number of plateaus increases as $U/t_h$ grows.

To support the numerical findings of this multi-plateau structure, let us consider a perturbative expansion of the current, $\textbf{J}(t)$, around the interaction $U$ such that it can be written as the sum of a non-interacting contribution $\rho^{(0)}(\vb{k},t)$, and an interacting one $\delta\rho(\vb{k},t)$, analogously to the central assumption in Landau's Fermi liquid theory that interactions can be turned on smoothly~\cite{landau1957theory}.~We therefore expand
\begin{align}
    \rho(\mathbf{k},t) &= \rho^{(0)}(\mathbf{k},t) + \sum_{m=1}^{\infty} U^m \delta\rho^{(m)}(\mathbf{k},t)
    \label{eq:perturbative ansatz}
    \\ n &= \sum_{\mathbf{k}} \rho(\mathbf{k},t),
\end{align}
enabling to split the current into a corresponding non-interacting and interacting contribution
\begin{align}{\label{current ansatz}}
\begin{split}
\textbf{J}(t) =& \sum_{\mathbf{k}} \textbf{v}(\mathbf{k}+\mathbf{A}(t)) \rho^{(0)}(\mathbf{k},t) \\
&+\sum_{m=1}^{\infty} U^m \sum_{\mathbf{k}}\textbf{v}(\mathbf{k}+\mathbf{A}(t)) \delta\rho^{(m)}(\mathbf{k},t).
\end{split}
\end{align}
The perturbative form of Eq.~\eqref{current ansatz} suggests that the different harmonic plateaus are associated with the contribution of increasing powers $U$ to the current, that is, with successive applications of the scattering term during the time evolution.~Indeed, we find that the intensity of a plateau with cutoff at $(r+1)n_{\text{FG}}$, where $r$ indexes the order of the plateau contribution from $\rho(\mathbf{k},t)$, is given by (see Appendix~\ref{App:U3 scaling} for details)
\begin{align}
I_{(r+1)n_{\mathrm{FG}}}(U) \propto \left| \sum_{s \ge r} a_{r,s} \, U^{3s} \, e^{-c_{r,s} U^2} \right|^2
\label{eq:intensity_fit non-app}
\end{align}
where $c_{r,s}$ is a damping factor related to the average scattering and $a_{r,s}$ is a prefactor related to the current (see Appendix~\ref{App:U3 scaling} for detailed expressions).

Equation~\eqref{eq:intensity_fit non-app} shows a $U^{3s}$ dependence of the intensity as well as a factor $e^{-c_{r,s} U^2}$ which acts as a damping factor and as a correction to the $U^{3s}$ contribution. To test this scaling, for each plateau structure in Fig.~\ref{fig:fermi_high_field_column}~(a) we select a well resolved harmonic below its cutoff (solid vertical lines) and plot its intensity as a function of $U$ in Fig.~\ref{fig:fermi_high_field_column}~(b). Each curve is then fitted to a power law $pU^j$, yielding the solid curves. Beyond the first plateau, the fit agrees well with the Fermi liquid numerical simulations, with the effective exponent $j$ increasing with the plateau number. As expected from the damping factor in Eq.~\eqref{eq:intensity_fit non-app}, our effective exponents are not integers which indicates that several orders in $U$ contribute to each plateau rather than a single one, with higher-orders responsible for the plateaus comprising the higher-harmonic orders (See Appendix~\ref{App:which rho where} for details). The contributions to each plateau are summarised in Table~\ref{tab:order_plateau_map}. From Fig.~\ref{fig:fermi_high_field_column}~(b), we can see that $j$ roughly follows in integer steps of $3$, as predicted by Eq.~\eqref{eq:intensity_fit non-app}.
We further highlight that a similar multi-plateau structure has also been reported in Ref.~\cite{ref29}, and attributed to the effect of Umklapp scattering under the electron-hole acceleration dynamics by laser fields and that the order of the plateau is the number of times a scattering events has taken place.~Umklapp scattering occurs when two particles collide with large enough wave vectors that their sum lands outside the first Brillouin zone and folding it back in via the reciprocal lattice vector $\mathbf{G}$ effectively flips the momentum with the crystal lattice absorbing the extra momentum kick~\cite{ref29}.

\begin{table*}[t]
\caption{Mapping between perturbative order $\rho_q^{(m)}(t)$ (where $m$ is the power of $U$), the complete set of plateaus $r \in \{1, \dots, r_{\max}(m)\}$ populated according to $r_{\max}(m) = 1 + \lfloor m/3 \rfloor$ (see Appendix~\ref{App:which rho where} for detailed derivation), the full harmonic span, and the physical role in the HHG spectrum.}
\label{tab:order_plateau_map}
\begin{ruledtabular}
\begin{tabular}{||c|c|c|c|c||}
Order $\rho_q^{(m)}$ & $U$-Power & Plateaus Contributed To ($r$) & Harmonic Span & Physical Role in HHG Spectrum \\
\hline
\multirow{2}{*}{$\rho_q^{(0)}$} & \multirow{2}{*}{$U^0$} & \multirow{2}{*}{$r = 1$ ($1\, n_{\mathrm{FG}}$)} & \multirow{2}{*}{$0 < n \le n_{\mathrm{FG}}$} & \multirow{2}{*}{Bare Fermi-gas plateau} \\
 &  & & & \\
\hline
\multirow{2}{*}{$\rho_q^{(1)}$} & \multirow{2}{*}{$U^1$} & \multirow{2}{*}{None ($\rho_q^{(1)} = 0$)} & \multirow{2}{*}{---} & \multirow{2}{*}{Vanishes as no $\mathcal{O}(U^1)$ term} \\
 &  & & & \\
\hline
\multirow{2}{*}{$\rho_q^{(2)}$} & \multirow{2}{*}{$U^2$} & \multirow{2}{*}{$r = 1$ ($1\, n_{\mathrm{FG}}$)} & \multirow{2}{*}{$0 < n \le n_{\mathrm{FG}}$} & Leading RTA damping \\
 &  & & & Renormalisation of Plateau 1 \\
\hline
\multirow{2}{*}{$\rho_q^{(3)}$} & \multirow{2}{*}{$U^3$} & \multirow{2}{*}{$r = 1, 2$ ($1\, n_{\mathrm{FG}}, 2\, n_{\mathrm{FG}}$)} & \multirow{2}{*}{$0 < n \le 2n_{\mathrm{FG}}$} & Generates Plateau 2 ($U^1_{\mathrm{MF}} \times U^2_{\mathrm{RTA}}$) \\
 &  & & & Modifies Plateau 1 \\
\hline
\multirow{2}{*}{$\rho_q^{(4)}, \rho_q^{(5)}$ }& \multirow{2}{*}{$U^4, U^5$} & \multirow{2}{*}{$r = 1, 2$ ($1\, n_{\mathrm{FG}}, 2\, n_{\mathrm{FG}}$)} & \multirow{2}{*}{$0 < n \le 2n_{\mathrm{FG}}$} & Subleading RTA damping \\
 &  & & & Corrections to Plateaus 1--2 \\
\hline
\multirow{2}{*}{$\rho_q^{(6)}$} & \multirow{2}{*}{$U^6$} & \multirow{2}{*}{$r = 1, 2, 3$ ($1\, n_{\mathrm{FG}}, 2\, n_{\mathrm{FG}}, 3\, n_{\mathrm{FG}}$)} & \multirow{2}{*}{$0 < n \le 3n_{\mathrm{FG}}$} & Generates Plateau 3 ($(U^3)^2$) \\
 &  & & & Modifies Plateaus 1--2 \\
\hline
\multirow{2}{*}{$\rho_q^{(3(r-1))}$} & \multirow{2}{*}{$U^{3(r-1)}$} & \multirow{2}{*}{$1, 2, \dots, r$ ($1\, n_{\mathrm{FG}}, \dots, r\, n_{\mathrm{FG}}$)} & \multirow{2}{*}{$0 < n \le r\, n_{\mathrm{FG}}$} & Generates Plateau $r$ ($(U^3)^{r-1}$)\\
 &  & & & Modifies Plateaus $1 \dots r-1$ \\
\end{tabular}
\end{ruledtabular}
\end{table*}

\subsubsection{Asymptotic behaviour of the harmonic spectra for the strongly interacting ($U\gg t_h$) Fermi liquid}
We now turn to the asymptotic behaviour of the spectrum in the high $U/t$ region of Fig.~\ref{fig:fermi_high_field_column}~(c) which we explain by deriving an expression for the normalised intensity of a given harmonic. This may be achieved by first calculating the electron distribution function from its transport equation to give (as derived in Appendix~\ref{fermi liquid cutoff law})
\begin{align}
    I(N)=\sum_{\mathbf{k}}\frac{\Gamma_{\mathbf{k}+\mathbf{A}(t)}(U,T)^2}{\Gamma_{\mathbf{k}+\mathbf{A}(t)}(U,T)^2+N^2\omega^2}e^{-\alpha(\theta) N}
\end{align}
where $\alpha(\theta)$ is a function of the laser frequency, temperature, hopping parameter, lattice constant, electric field amplitude and the orientation of laser on the lattice bonds whose exact form is derived in Appendix~\ref{fermi liquid cutoff law}, with the scattering rate is approximated by a constant~\cite{Iotti2017Wigner}. Taking the high scattering limit of this ($\Gamma\gg N\omega$), yields the relationship
\begin{align}
    I(N)\approx e^{-\alpha(\theta) N}
    \label{eq:asymptotic equation}
\end{align}
which is independent of the scattering, and hence interaction strength; it also has asymptotic behaviour.~The reason for this asymptotic behaviour is that the laser field is continuously shifting the target equilibrium state ($\delta\rho_{\mathrm{eq}}(t)$) and the electron distribution ($\delta\rho(t)$) wants to thermalise.~Below the asymptotic region the scattering time is slower than the harmonic oscillation period ($\tau_{\text{scatter}}>1/N\omega$) so the electron distribution lags behind the laser field.~Increasing scattering speeds up the relaxation, reducing this so called lag.~When approaching the asymptote, the scattering becomes faster ($\tau_{\text{scatter}}\ll 1/N\omega)$ and the electron distribution follows the equilibrium state much more closely, almost instantaneously at the asymptote, hence meaning an increase in the scattering will only mean the equilibrium state is reached more quickly, which when it is already almost instantaneous means very little difference in the spectra will occur. 

\subsubsection{Recession of the harmonic spectra in the Fermi liquid}
Interestingly, Fig.~\ref{fig:fermi_high_field_column}~(c) shows that the harmonic cutoff for the Fermi liquid seems to exhibit a substructure recession at around an interaction strength of $U_c/t_h \simeq 3$ where the intensities of the first and second plateaus merge yielding a uniform plateau structure with cutoff at $2n_{\text{FG}}$. Here, we argue that this feature may be explained by the consideration of competing physical regimes. On the one hand, interactions giving rise to a Fermi liquid are repulsive and tend to localize electrons in the lattice; on the other hand, the hopping term, also referred to as kinetic energy, favours delocalization along the lattice, and are dominant close to the Fermi gas regime, that is, for small $U/t_h$. It is therefore a natural question to consider at which value of $U/t_h$ does the system transition from a kinetic to an interaction dominant regime. This condition is achieved when equating the hopping and interaction energies and solving for the value of the interaction to which this corresponds to. A value of $U/t_h\approx3.375$ is recovered which lies closely to this recession at $U/t_h\approx3$ (see Appendix~\ref{recession} for a more detailed derivation).~We therefore interpret that the recession at this value of the interaction is due to the competing repulsion and hopping of the quasiparticles and at this interaction strength in particular, they cancel out resulting in a suppression of the electron oscillations which produce the intraband current and harmonics.~At this critical value of the interaction strength the low order harmonics, corresponding to the non-interacting contribution, are suppressed~\cite{Heide2024Ultrafast}.

\subsection{Harmonic-resolved analysis: effects of temperature and laser orientation}\label{temp and laser orientation}
Having characterised the global features of the HHG spectra in the Fermi gas and Fermi liquid regimes, namely the cutoff, plateau structure and their dependence on the interaction strength and field amplitude, we now turn to a more detailed, harmonic-resolved analysis.~Specifically, we examine how the temperature and the laser polarization angle affect the intensity and angular emission pattern of individual harmonic orders, and how this differs between the two regimes.

\subsubsection{Temperature dependence}
\begin{figure*}[!htbp]
\centering
\includegraphics[width=1\textwidth]{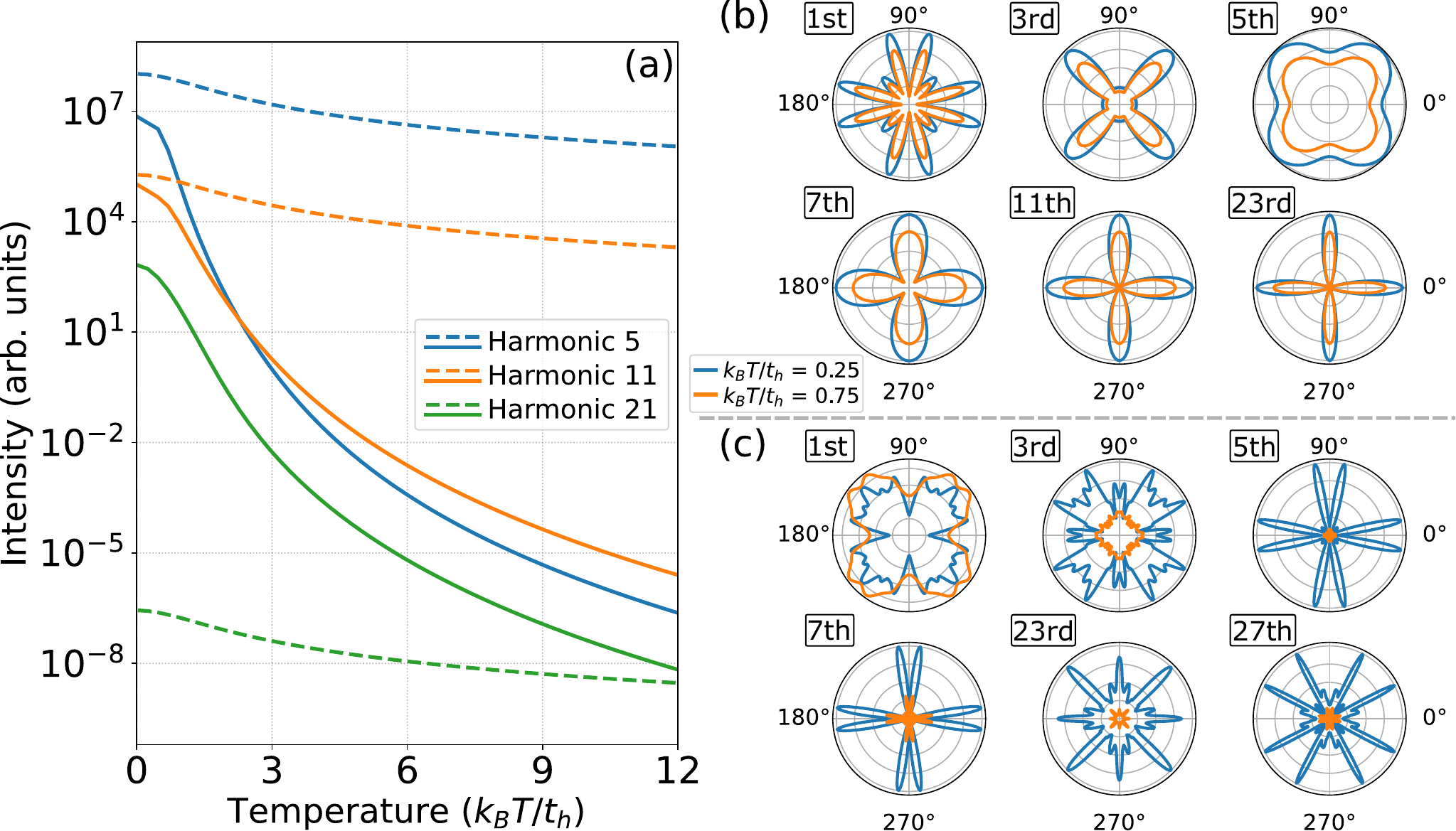}
\caption{Analysis of specific harmonic intensities. Panel (a) shows a comparison between the temperature dependent intensities of specific harmonics for the Fermi gas (dashed line) and liquid (solid line), (b) the normalised Fermi gas intensity across varying laser orientation angles and temperatures ($T/t_h=0.25, 0.75$), and (c) the corresponding normalised Fermi liquid intensity profiles across varying laser orientation angles and temperatures ($T/t_h=0.25, 0.75$ and $U/t_h=8.75\times10^{-3}$).}
\label{fig:harmonic_yield_column}
\end{figure*}

From a global perspective, the temperature $T$ provides the electrons with thermal energy, which disorders their initial state and reduces the coherence of their collective response to the field. Accordingly, Fig.~\ref{fig:harmonic_yield_column}~(a) shows that the harmonic intensity decreases with increasing $T$ in both models, but the decrease is gradual in the Fermi gas (dashed curves) and comparatively stronger in the Fermi liquid (solid curves), a difference that reflects how the electrons respond to temperature in each regime. In the Fermi gas, the electrons are non-interacting, so their occupations remain fixed throughout the pulse.~What changes with the temperature is their initial distribution, i.e., the Fermi-Dirac distribution, so that states just above the Fermi energy become partially occupied and states below it partially emptied.~Thus, while each electron with initial momentum $\vb{k}_0$ still follows the same trajectory in reciprocal space $\vb{k}(t) = \vb{k}_0 + \vb{A}(t)$ as at $T=0$, increasing $T$ therefore changes how much each trajectory contributes to the total current, yielding an overall rescaling of the spectrum while leaving its plateau shape and cutoff unchanged.

Apart from reshaping the initial electronic distribution, in a Fermi liquid temperature also enters in the scattering rate [Eq.~\eqref{eq:scattering rate}], representing the rate at which a quasiparticle loses its quantum phase coherence due to collisions with other electrons in the Fermi sea \cite{Eshkol2006,Saminadayar2007}. During the laser pulse, electrons are driven away from equilibrium and assuming that electrons spend a characteristic excursion time $\tau$ before emitting a harmonic and that the emission is exponentially suppressed by the scattering rate~\cite{deKeijzer2024}, the current may be written as
\begin{align}
    J(\omega,T)\approx J_0(\omega,T)e^{-\Gamma_{\mathbf{k}+\mathbf{A}(t)}(U,T)\tau},
    \label{eq:excursion time}
\end{align}
where $J_0(\omega,T)$ is the current before a scattering event can take place. Considering that the intensity $(Y(\omega,T))$ of a harmonic is proportional to the modulus squared of the current, the ratio of the intensities for harmonics at zero temperature and at a non-zero is, in logarithmic scale
\begin{align}
    \ln{\left(\frac{Y(\omega,T)}{Y(\omega,0)}\right)}\propto T^{-2},
\end{align}
which shows that the harmonic intensity drops off with a scaling related to the square of the temperature and that this relationship is directly linked to the Fermi liquid quasiparticle lifetime if the assumption which lead to to Eq.\eqref{eq:excursion time} holds for our system.~The lowest harmonic orders however seem to be more weakly dependent on temperature, an effect that is due to the fact that they are generated by the non-interacting contribution to the current which dominates for low harmonic orders.~For the higher order harmonics which are generated from the interacting contribution to the current, increasing the temperature results in a shorter lifetime for the quasiparticles before they decay into the background sea and no longer contribute to the HHG process. This contrasts with the Fermi gas model in which particles have an infinite lifetime and where temperature dependence comes purely from the smearing of the Fermi-Dirac function with non zero temperature.

\subsubsection{Angular emission patterns and its dependence on the laser orientation}
\label{sec:angular emission patterns}
As shown in Eq.~\eqref{Eq:cutoff:FG}, the laser orientation on the lattice influences where the cutoff lies. Due to the symmetry of the square lattice, we would expect there to be a corresponding symmetry in the harmonic intensity when the laser orientation to the lattice is rotated as is shown in Figs.~\ref{fig:fermi_gas_4panel} and~\ref{fig:fermi_spectra_fullpage}, though the specific shape of this symmetry changes depending on the harmonic \cite{PhysRevA.96.063412,Juergens2024}. 

Figure~\ref{fig:harmonic_yield_column}~(b) and (c) display the intensity dependence of various harmonic orders as a function of the laser orientation for the Fermi gas and Fermi liquid regimes, respectively. For the highest harmonic orders in the Fermi gas regime, the shape of the obtained plots may be explained by considering that the laser needs to impart as much energy as possible to facilitate the emission of these harmonics. The maximum harmonic energies are created by the largest electron oscillations which, since the tight binding model considered in this work facilitates nearest neighbour hopping only, means the electron oscillations are maximum when the laser points directly along one of the bonds since the component of the laser light along the bond is maximised. This is the reason why the high harmonics only seem to exist when the laser aligns with the lattice edges, i.e., at integers of $\pi/2$ radians. For the lower harmonics, such an alignment is not strictly necessary as they are of lower energy, and so do not require the maximum possible energy from the laser resulting in different angles at which the intensity peaks. 

The structure of the emission patterns in Fig.~\ref{fig:harmonic_yield_column}~(b) may be analytically explained by considering two possible forms of the current (see Appendix~\ref{laser orientation} for more details)
\begin{align}
I_n(\theta) \propto\begin{cases} |J_n(Z\cos(\theta))|^2 + |J_n(Z\sin(\theta))|^2 &\text{(Form 1)} \\ |J_n(Z\cos(\theta)) + J_n(Z\sin(\theta))|^2&\text{(Form 2)}
\end{cases}
\end{align}
where $Z=8.07$.~These different forms of the current yield different solutions for the turning point and minima, with each of them associated with a different physical interpretation.~Form 1 yields zero only when both individual terms are zero, whereas form 2 can be zero when the superposition between the two contributions vanishes, i.e., destructively interfere. The physical interpretation of a minimum in form 1 is that the current in each direction is zero. For form 2, the interpretation is that x and y currents can be non zero but they sum to zero, through destructive interference. Hence, the electron currents which produce the rotated cross shape in the intensity plots are the result of a superposition of 2 intensities. We may therefore phenomenologically determine the physical mechanism producing a harmonic by matching the set of solutions for the minima and turning points to the solutions visible in the plots. These set of solutions were possible to determine without much difficulty due to the relatively simple analytic form of the current for the Fermi gas. In contrast, the Fermi liquid current does not have a simple analytic form. While an approximate analytic expression can be derived, we do not derive a form beyond $\mathcal{O}(U^2)$~[Eq.~\eqref{eq:rho2} in Appendix~\ref{App:FG cutoff integers}] in this work.

When interactions are turned on we enter the Fermi liquid regime, however, the emission patterns change substantially compared with those of the Fermi gas~[Fig.~\ref{fig:harmonic_yield_column}~(c)]. Unlike the Fermi gas, for which the high-harmonic emission exhibits a well-defined and consistent pattern across increasing orders, the interacting regime displays enhanced intensities for field orientations aligned across the lattice, and that differ from one harmonic to the other. When considering the full harmonic spectrum, these additional contributions blur the $C_4$ symmetry observed in the Fermi gas~[Figs.~\ref{fig:fermi_gas_4panel}~(c) and \ref{fig:fermi_spectra_fullpage}~(b)]. We interpret this rotated cross-like pattern as arising from the superposition of contributions associated with horizontal and vertical hopping, which become simultaneously accessible when the laser field is oriented diagonally across the lattice.

\section{CONCLUSION}
In this work, we have studied HHG in a Fermi gas and Fermi liquid within the tight-binding approximation and on a square lattice, allowing us to understand how the presence of e-e interactions can modify the HHG spectral features.~In the gas, the occupations are frozen during the pulse and the emission is governed entirely by the Bloch motion of the Fermi sea, giving a single plateau whose cutoff is set by the Bloch frequency and the polarization angle~[Fig.~\ref{fig:fermi_gas_4panel}]. The introduction of e-e interactions, marking the transition to a Fermi liquid, break this picture as occupations become time-dependent. As consequence, the cutoff is extended~[Fig.~\ref{fig:fermi_spectra_fullpage}] and the dependence with the driving field polarization more complex~[Fig.~\ref{fig:harmonic_yield_column}] and, at sufficiently strong fields, a multiplateau structure emerges, with edges located at multiples of the gas cutoff and intensities that follow effective power laws in the interaction strength~[Fig.~\ref{fig:harmonic_yield_column}]. The effect of varying temperature makes this contrast further explicit, rescaling the gas-generated spectrum uniformly through the thermal occupation of the initial state, whereas in the liquid it also enters the scattering rate and suppresses the emission more strongly~[Fig.~\ref{fig:harmonic_yield_column}]. Thus, these results further highlight the sensitivity of the harmonic response to the presence of electronic interactions, suggesting HHG as a probe of interaction-induced dynamics in correlated systems~\cite{silva_high-harmonic_2018,roy_nonlinear_2020,alcala_high-harmonic_2022,dziurawiec_high_2026}.

Looking ahead, the model considered in this work could be generalised to other lattices such as the hexagonal (honeycomb) lattice which exists in graphene to gain further insight on the effect of e-e interactions \cite{ref12,ref14,ref30}, as well as expanding the theory to include the interband HHG mechanism. One could also improve the model to include other interactions such as in the extended Hubbard model \cite{ref30,ref50,ref51,ref52,ref53,ref54} to investigate further effects which can further set HHG as an all-optical spectroscopical probe of strongly correlated systems.

\section*{ACKNOWLEDGMENTS}
L.~R.~acknowledges funding from UK Engineering and Physical Sciences Research Council (EPSRC) Funding, Grant EP/Z534882/1.

J.~R.-D. and C.~F.~M.~F.~acknowledge funding from UK Engineering and Physical Sciences Research Council (EPSRC) Funding, Grant UKRI2300 - Attosecond Photoelectron Imaging with Quantum Light (APIQuL).

ICFO-QOT group acknowledges support from:MCIN/AEI (PGC2018-0910.13039/501100011033,  CEX2019-000910-S/10.13039/501100011033, Plan National STAMEENA PID2022-139099NB, I00, project funded by MCIN/AEI/10.13039/501100011033 and by the ``European Union NextGenerationEU/PRTR'' (PRTR-C17.I1), FPI); Fundació Cellex; Fundació Mir-Puig; Generalitat de Catalunya (European Social Fund FEDER and CERCA program;Barcelona Supercomputing Center MareNostrum (FI-2023-3-0024); EU funding  (EU Horizon 2020 FET-OPEN QU-ATTO, 101168628, HORIZON-CL4-2022-QUANTUM-02-SGA  PASQuanS2.1.

\bibliography{references.bib}{}

\appendix

\begin{center}
    \textbf{APPENDIX}
\end{center}

\section{Cutoff laws}
\subsection{Fermi gas cutoff law}{\label{fermi gas cutoff law}}
We may begin by writing a general form for the current obtained as the product of the distribution function and of the charge velocity, i.e., the gradient of the band structure, summed over all momentum states. We can then decompose this, following a Peierls substitution, using trigonometric identities as follows
\begin{equation}
    \textbf{J}(t)\propto\sum_{\mathbf{k}\in 1BZ} \rho^{(0)}(\mathbf{k},t) \mathbf{v}(\mathbf{k}+\mathbf{A}(t))
\end{equation}
which using a parallelly oriented laser and considering the x dimension only as a way to keep calculations reasonably concise is
\begin{equation}
\begin{split}
    J_x(t) &\propto \sum_{k_x \in 1BZ} \rho^{(0)}(k_x,t) \left[ \sin\left((k_x + A(t)\right)a)\right]\cos{(\theta)} \\
    &= \sum_{k_x \in 1BZ} \rho^{(0)}(k_x,t) \Big[ \sin(k_x a) \cos(A(t) a) \\
    &\quad\quad\quad\quad + \cos(k_x a) \sin(A(t) a)\Big]\cos{(\theta)}.
\end{split}
\end{equation}
The first and third terms within the brackets are odd, and thus zero once summed over all momenta in the first Brillouin zone
\begin{align}{\label{A2}}
    &J_x(t)\propto \underbrace{\left( \sum_{k_x \in 1BZ} \rho^{(0)}(k_x,t) \cos(k_x a) \right)}_{\text{scales intensity}} \underbrace{\sin(A(t) a)\cos{(\theta)}}_{\text{scales cutoff}}.
\end{align}
We now consider the effect of only the second term in Eq.~\eqref{A2} since it is only the time dependent part which scales the cutoff as it dictates how the spectrum behaves at each frequency and the time independent part simply scales the harmonic intensity.
In order to derive the cutoff law, this time dependent part may now be formulated in terms of Bessel functions $\mathcal{J}_{2n+1}(z)$ as follows~\cite{Watson1922}
\begin{align}
    &\sin(A(t) a) \propto \sum_{n=0}^{\infty} \mathcal{J}_{2n+1}(z) \sin\left((2n+1) \omega t\right),
\end{align}
where we have assumed a monochromatic field which can numerically approximate our many-cycle sine squared pulsed field, giving rise to only odd harmonics in the resulting spectrum. Given that the Bessel functions $\mathcal{J}_{N
}(z)$ (where $N=2n+1$ is the harmonic order) display an exponential drop off in intensity when its argument is equal to its order~\cite{Watson1922}, that is, $z \simeq N $, we therefore find the cutoff of the spectrum
\begin{equation}
    z = \frac{E_0 a}{\omega} \implies n_{\text{FG}} = \frac{E_0 a}{\omega}\cos{(\theta)}.
\end{equation}

\subsection{Fermi liquid cutoff law}{\label{fermi liquid cutoff law}}
The total driven current density $J(t)$ in a single energy band with a parallelly oriented laser in the x direction given by
\begin{equation}
J_x(t) = \sum_{k_x\in 1BZ} v_x(k_x+A(t)) \, \rho(k_x),
\end{equation}
where $\rho(k_x)$ represents the electron distribution function, obeying the transport equation
\begin{equation}
\frac{\partial \rho(\mathbf{k},t)}{\partial t} = -\Gamma_{\mathbf{k}+\mathbf{A}(t)}(U,T) \Big[ \rho(\mathbf{k},t) - \rho_{\mathrm{eq}}(\mathbf{k},t) \Big],
\end{equation}
with the instantaneous equilibrium distribution defined by $\rho_{\mathrm{eq}}(\mathbf{k},t) = n_F\big(\epsilon(\mathbf{k}+\mathbf{A}(t))\big)$.
I assume a separable solution in line with the Landau assumption that interactions may be turned on smoothly
\begin{equation}
\rho(\mathbf{k},t) = \rho^{(0)}(\mathbf{k},t) + \sum_{m=1}^{\infty} U^m \delta\rho^{(m)}(\mathbf{k},t),
\end{equation}
where $\rho^{(0)}(\mathbf{k},t)$ is the non-interacting distribution function and $\delta\rho(\mathbf{k})$ is the interacting distribution function which encapsulates the effects of interactions. Decomposing the current density $J(t)$ leads to
\begin{align}
J_x(t) = &\underbrace{\sum_{k_x\in 1BZ} v_x(k_x+A(t)) \rho^{(0)}(k_x,t)}_{\text{Fermi gas term } (U/t_h=0)} \nonumber \\
&+ \underbrace{\sum_{m=1}^{\infty} U^m \sum_{k_x}v_x(k_x+A(t)) \delta\rho^{(m)}(k_x,t)}_{\text{Interaction term } (U/t_h \neq 0)}.
\end{align}
Where from now on I define the following
\begin{align}
    \delta\rho(\mathbf{k},t)=\sum_{m=1}^{\infty} U^m \delta\rho^{(m)}(\mathbf{k},t).
\end{align}
\subsubsection{Non-interacting contribution ($U/t_h = 0$)}
For the non-interacting single-band system, if we assume a monochromatic field (which numerically approximates our many-cycle pulse well)
\begin{align}
    E_x(t) &= -E_0 \sin(\omega t), \\
    A_x(t) &= \frac{E_0}{\omega} \cos(\omega t),
\end{align}
the group velocity $v_x$ scales as
\begin{align}
v_x &\propto \sin\left((k_x + A(t))a\right) \nonumber \\
&= \sin\left(k_x a - \frac{E_0 a}{\omega}\cos{(\theta)} \sin(\omega t)\right) \nonumber \\
&= \sum_N \mathcal{J}_N(Z) \sin(ka - N\omega_1 t),
\end{align}
where $J_N(Z)$ is the Bessel function of the first kind with argument
\begin{equation}
Z_{\mathrm{across}} = \frac{E_0 a}{\omega}
\end{equation}
which matches the cutoff for a parallelly oriented laser as one would expect.

\subsubsection{Interacting contribution($U/t_h \neq 0$)}
In order to derive a cutoff law for the interacting contribution we assume an effective uniform scattering rate, which is done solely in this derivation to make the analytics tractable, $\Gamma_{\mathbf{k}}(U,T) \to \Gamma(T)$ \cite{Iotti2017Wigner}, so the transport equation for the perturbation $\delta\rho(\mathbf{k})$ now reads
\begin{equation}
\frac{\partial \delta\rho(\mathbf{k})}{\partial t} = -\Gamma(T) \Big( \delta\rho(\mathbf{k}) - \delta\rho_{\mathrm{eq}}(\mathbf{k}) \Big).
\end{equation}
Taking the Fourier transform ($\mathrm{FT}$) so to be in the frequency domain at harmonic $N\omega$
\begin{equation}
i N \omega \, \delta\rho(\mathbf{k},N \omega) = -\Gamma(T) \Big( \delta\rho(\mathbf{k},N \omega) - \rho_{\mathrm{eq}}(\mathbf{k},N \omega) \Big),
\end{equation}
which gives
\begin{equation}
\delta\rho(\mathbf{k},N \omega) = \frac{\Gamma(T)}{\Gamma(T) + i N \omega} \, \rho_{\mathrm{eq}}(\mathbf{k},N \omega).
\end{equation}
The equilibrium distribution $\rho_{\mathrm{eq}}(\mathbf{k},t) = \big[\exp\big(\frac{\epsilon(\mathbf{k},t)}{T}\big) + 1\big]^{-1}$ possesses poles in the complex time plane when
\begin{equation}
\epsilon(\mathbf{k},t) = i \pi T.
\end{equation}
Expanding the dispersion relation $\epsilon(\mathbf{k},t)$ near the Fermi surface crossing time $t_0$ (where $\epsilon(\mathbf{k},t_0) = \mu$ and the field contribution is now included via the $t$ dependence)
\begin{equation}
\epsilon(\mathbf{k},t_0 + i\tau) \approx \mu + i\tau \left. \frac{\partial\epsilon}{\partial t} \right|_{t_0} = \mu + i\tau \left. \frac{\partial\epsilon}{\partial t} \right|_{t_0}
\end{equation}
and equating this to $\mu + i\pi T$ yields the complex time shift $\tau$
\begin{equation}
\tau = \frac{\pi T}{\left. \frac{\partial\epsilon}{\partial t} \right|_{t_0}}.
\end{equation}
By the residue theorem, the Fourier component $\rho_{\mathrm{eq}}(\mathbf{k},N\omega)$ decays exponentially as $e^{-N\omega\tau}$ \cite{trefethen2019approximation}. Thus, the interaction perturbation scales as
\begin{equation}
\delta\rho(\mathbf{k},N\omega) \propto \frac{\Gamma(T)}{\Gamma(T) + i N\omega} \exp\left( -N \frac{\pi T \omega}{\left.\frac{\partial\epsilon}{\partial t}\right|_{t_0}} \right).
\end{equation}
The harmonic yield $I_N \propto |\sum_{\mathbf{k}}\delta\rho(\textbf{k},N\omega)|^2$ is given by
\begin{equation}
I_N = \sum_{\mathbf{k}} \frac{\Gamma(T)^2}{\Gamma(T)^2 + N^2 \omega^2} \, e^{-\alpha N},
\label{eq:intensity def}
\end{equation}
where the decay parameter $\alpha$ and $\frac{\partial\epsilon}{\partial t}$ are defined as
\begin{equation}
\alpha(\theta) = \frac{2 \pi T \omega}{\left. \frac{\partial\epsilon}{\partial t} \right|_{t_0}}, \qquad \left.\frac{\partial\epsilon}{\partial t}\right|_{t_0} = \textbf{v} \cdot \textbf{E} = 2 t a E_0 \cos{(\theta)}.
\label{eq: alpha definition}
\end{equation}
To determine the harmonic cutoff $N_{\mathrm{cutoff}}$ corresponding to a relative noise threshold $10^{-b}$ compared to the normalised intensity
\begin{equation}
\sum_{\mathbf{k}}\frac{\Gamma(T)^2}{\Gamma(T)^2 + N_{\mathrm{cutoff}}^2 \omega^2} \, e^{-\alpha N_{\mathrm{cutoff}}} = 10^{-b}.
\end{equation}
The parameter $b$ is entirely empirical and must be determined by reading from the spectra the relative intensity drop off. Then taking the natural logarithm yields
\begin{equation}
\ln\left(\sum_{\mathbf{k}} \frac{\Gamma(T)^2}{\Gamma(T)^2 + N_{\mathrm{cutoff}}^2 \omega^2} \right) - \alpha(\theta) N_{\mathrm{cutoff}} = -b \ln(10).
\end{equation}
Using a first order linear guess of $N_0 = \frac{b \ln(10)}{\alpha(\theta)}$, a single Newton-Raphson iteration gives the analytic cutoff as
\begin{align}
N_{\mathrm{cutoff}} &= N_0 \\ &- \frac{\alpha(\theta) N_0 + \ln\left(\sum_{\mathbf{k}}\left(1 + \frac{\omega^2}{\Gamma(T)^2}\right) N_0^2\right) - b\ln(10)}{\alpha + \frac{2\omega^2 N_0}{\Gamma(T)^2 + \omega^2 N_0^2}}.
\end{align}
Combining both the non-interacting and the interacting contributions gives the cutoff to be given by
\begin{align}
N_{\mathrm{cutoff}} &= \max\Biggl[ \frac{E_0 a}{\omega_1} \cos(\theta), \\
&\frac{b \ln(10) \left.\frac{\partial\epsilon}{\partial t}\right|_{t_0}}{2 \pi T \omega} - \frac{1}{\alpha(\theta)} \ln\left( \sum_{\mathbf{k}}\left(N_0^2 + \frac{\omega^2 N_0^2}{\Gamma(T)^2}\right) \right) \Biggl].
\end{align}
It is important to note that this cutoff, like the Fermi gas one, predicts not where the full spectrum ends but where the first significant drop off in intensity is in the HHG spectrum, as defined through the empirical parameter $b$.

\section{Fermi liquid multi-plateau structure}{\label{spe}}
We again begin by assuming a monochromatic field, which numerically approximates our many-cycle sine squared pulsed field
\begin{align}
    E_x(t) &= -E_0 \sin(\omega t), \\
    A_x(t) &= \frac{E_0}{\omega} \cos(\omega t),
\end{align}
and use this to calculate an expression for the band structure
\begin{align}     
\varepsilon(\textbf{k}, t) &= \epsilon(\textbf{k} + \textbf{A}(t)) + U n \label{eq: energy bands total} \\     
&= -2t \Big( \cos\Big(k_x a - \frac{E_0 a}{\omega} \cos(\omega t)\Big) \nonumber \\     
&\qquad\qquad+ \cos(k_y a) \Big) -\mu + U n
\end{align}
where $n$ is the average electron number per site. We may now take the derivative of the band structure to get the group velocity
\begin{align}
    v_x(\textbf{k}, t) &= \partial_{k_x} \, \varepsilon(\textbf{k}, t) \\
    &= 2ta \sin\left(k_x a - \frac{E_0 a}{\omega} \cos(\omega t)\right) \\
    &= -i ta \left( e^{i\left(k_x a - z \cos(\omega t)\right)} - e^{-i\left(k_x a - z \cos(\omega t)\right)} \right).
\end{align}

We now suppose that the distribution function $\rho(\textbf{k}, t)$ has a perturbative solution to Eq.~\eqref{transport equation}
\begin{align}
    &\rho(\mathbf{k},t) = \rho^{(0)}(\mathbf{k},t) + \sum_{m=1}^{\infty} U^m \delta\rho^{(m)}(\mathbf{k},t)
    \label{rho ansatz}
    \\
    &\text{With: }n = \sum_{\mathbf{k}} \rho(\mathbf{k},t)
\end{align}
which is within our system regime as demonstrated in Fig.~\ref{fig:fermi_high_field_column}~(c). We assume the interacting part to be periodic, and now include the time dependence of the field by $t$, so we can take the Fourier transform
\begin{equation}
    \delta\rho^{(m)}(\textbf{k}, t) = \frac{1}{\sqrt{V}}\sum_{\Omega} \delta\rho_{\Omega}^{(m)}(\textbf{k}, \Omega) e^{i \Omega t}.
\end{equation}

This enables us to write an analytic form for the current due to the inclusion of interactions which is also assumed to be periodic so we may Fourier transform it
\begin{equation}
\begin{split}
    J_x^{(m)}(t) &= \sum_{k_x} v_x(k_x, t) \, \delta\rho^{(m)}(k_x, t) \\
    J_x^{(m)}(N\omega) &= \frac{1}{T\sqrt{V}} \int_0^T dt \, J_x^{(m)}(t) e^{-i N \omega t} \\
    &= \frac{1}{T\sqrt{V}} \sum_{k_x, \Omega} \int_0^T dt \left( e^{i(k_x a - z \cos(\omega t))} - \right. \\
    &\quad \left. e^{-i(k_x a - z \cos(\omega t))} \right) \delta\rho_{\Omega}^{(m)}(k_x,\Omega) e^{i \Omega t} e^{-i N \omega t}.
\end{split}
\end{equation}
Which is a saddle point type integral with the action
\begin{equation}
    S(t) = \pm k_x a - z \cos(\omega t) + \Omega t - N \omega t
\end{equation}
which may be differentiated to give the saddle point equation
\begin{align}
    \frac{d S(t)}{dt} = 0 \xrightarrow{\hspace{1.5cm}} z \sin(\omega t) &= N - \Omega \\
    \sin(\omega t) &= \frac{N - \Omega}{z}
\end{align}
And then by using the condition that the sine function must always be smaller than or equal to $1$, and taking the cutoff to be at the maximum, when the sine function is equal to $1$
\begin{align}
    \frac{N - \Omega}{z} &\le 1 \\
    N - \Omega &= z \quad \text{at the cutoff}.
\end{align}
Then, assuming $\Omega$ has a periodic recurrence value of $\Omega_c$ linked to $\Omega$ by the integer $m$
\begin{align}
    N - z &= m \Omega_c , \quad \Omega = m \Omega_c \\
    m &= \frac{N - z}{\Omega_c} ,\quad m = \text{the number of cutoffs}
\end{align}
The empirical parameter $\Omega_c$ was introduced phenomenologically as a way to explain the multi-plateau structure but closely coincides with the Fermi gas cutoff with this property analytically justified in Appendices~\ref{App:FG cutoff integers} and \ref{App:U3 scaling}.

\section{Harmonic cutoff recession at $U/t_h\approx 3$}{\label{recession}}
To determine the crossover from the kinetic into the interaction dominated regime, we compare the mean-field interaction energy per electron against the characteristic kinetic hopping energy. The tight-binding Hamiltonian in the mean-field approximation reads
\begin{equation}
    \hat{H}_{\text{mf}} = \sum_{\textbf{k}\in 1BZ} \epsilon(\textbf{k}) c_{\textbf{k}}^\dagger c_{\textbf{k}} + U n \sum_{\textbf{k}\in 1BZ} c_{\textbf{k}}^\dagger c_{\textbf{k}},
\end{equation}
with the band population given by
\begin{align}
n = \left(\frac{a}{2\pi}\right)^2 \int_{-\pi/a}^{\pi/a} \int_{-\pi/a}^{\pi/a} \frac{1}{e^{(\varepsilon(\mathbf{k}) - \mu)/T} + 1} \, dk_x \, dk_y
\end{align}
and where $\varepsilon(\textbf{k},t)$ is as defined in Eq.~\eqref{eq: energy bands total}. The kinetic scale governing individual nearest-neighbour hopping events is given by the hopping parameter $t_h$, whereas the mean-field interaction potential experienced by an electron traversing the crystal is $E_{\text{int}} = U n$. As the mean-field repulsion energy increases through the kinetic hopping amplitude ($E_{\text{int}} \approx t_h$), the system transitions from a kinetic into an interaction dominant regime
\begin{align}
    U_c n &= t \implies U_c/t_h = \frac{1}{n}.
    \label{eq:U_c self con}
\end{align} 
The critical value of this interaction strength $U_c/t_h$ may be self consistently solved for from Eq.~\eqref{eq:U_c self con} as the function $n$ is itself a function of the interaction strength to give a value $U_c/t_h\approx3.375$. After the value of the interaction strength increases beyond this critical point, the harmonic spectrum exhibits a recession as the system moves into an interaction dominant regime. This results in a recession of the non-interacting Fermi gas contribution to the spectrum.

\section{Effect of laser orientation}{\label{laser orientation}}
The orientation of the laser affects the cutoff of the spectra and the yield of the harmonics is plotted below. To explain the structures seen in Fig.~\ref{fig:harmonic_yield_column}, we consider the two possible forms of the current for the non-interacting contribution
\begin{align}
(\text{Form }1)\space I_n(\theta) &\propto |J_n(Z\cos(\theta))|^2 + |J_n(Z\sin(\theta))|^2 
\label{Eq:Form 1 Current} \\
(\text{Form }2)\space I_n(\theta) &\propto |J_n(Z\cos(\theta)) + J_n(Z\sin(\theta))|^2
\label{Eq:Form 2 Current}
\end{align}
where $Z=8.07$. To explain the turning points and minima of the intensity plots in Figs.~\ref{fig:harmonic_yield_column}~(b) and (c) we consider the zeros of the derivatives of and the zeros of these two forms of the current respectively, where each type of solution has a different physical interpretation. Form 1 yields zero only when both individual terms are zero, whereas form 2 can be zero only when the individual functions are the negative of one another. The physical interpretation of form 1 is simple, current in each direction is zero. For form 2, the interpretation is that individual currents can be non zero but they sum to zero, meaning they destructively interfere. The physical mechanism of the system may be determined by matching which set of solutions matches the plots. The solutions for the Fermi gas case are shown in Table~\ref{bessel table}. It is important to note that this approach was formulated phenomenologically to describe Figs.~\ref{fig:harmonic_yield_column}~(b) and (c).
\begin{table*}[t]
\caption{Extrema and Turning Points Across Harmonics for the Fermi Gas}
\label{bessel table}
\begin{ruledtabular}
\begin{tabular}{|| c | c | c | c | c | c || } 
\textbf{Harmonic} & \textbf{Condition} & \textbf{Root ($x$)} & \textbf{$\theta$ ($Z\cos\theta = x$)} & \textbf{$\theta$ ($Z\sin\theta = x$)} & \textbf{Additional Notes} \\
\hline
\multirow{2}{*}{H1} & $\mathcal{J}_1(x) = 0$  & 3.83, 7.02 & $28.4^\circ$, $29.5^\circ$ & $61.7^\circ$, $60.4^\circ$ & \multirow{2}{*}{Form $1$ (Eq.~\eqref{Eq:Form 1 Current})} \\
                            & $\mathcal{J}_1'(x) = 0$ & 1.84, 5.33 & $76.8^\circ$, $48.7^\circ$ & $13.2^\circ$, $14.3^\circ$ & \\
\hline
\multirow{2}{*}{H3} & $\mathcal{J}_3(x_1)+\mathcal{J}_3(x_2) = 0$  & \multirow{2}{*}{-}  & $20.1^\circ$, $69.9^\circ$ & \multirow{2}{*}{-}  & Form $2$ (Eq.~\eqref{Eq:Form 2 Current}) \\
                            & $\mathcal{J}_3'(x_1)+\mathcal{J}_3'(x_2) = 0$ &        & $44.7^\circ$           &                & General solutions for $\theta$ \\
\hline
\multirow{2}{*}{H5} & \multirow{2}{*}{$\mathcal{J}_5'(x_1)+\mathcal{J}_5'(x_2) = 0$}  & \multirow{2}{*}{-}       &\multirow{2}{*}{$45^\circ$}              & \multirow{2}{*}{-}               & Form $2$ (Eq.~\eqref{Eq:Form 2 Current}) \\
                            &  &        &                &                &General solutions for $\theta$ \\
\hline
\multirow{3}{*}{H7}                  & \multirow{3}{*}{$\mathcal{J}_7'(x) = 0$} & \multirow{3}{*}{$x > Z$}    & \multirow{3}{*}{$0^\circ$}                  & \multirow{3}{*}{$90^\circ$}                 & Form $1$ (Eq.~\eqref{Eq:Form 1 Current}). \\
                            &               &            &                            &                            & Minima at $\sim 45^\circ$ where $\frac{dI}{d\theta} = 0$. \\
                            &               &            &                            &                            & Uses boundary condition $x = Z$. \\
\hline
\multirow{3}{*}{H11+}                 & \multirow{3}{*}{$\mathcal{J}_{11+}'(x) = 0$} & \multirow{3}{*}{$x > Z$}    & \multirow{3}{*}{$0^\circ$}                  & \multirow{3}{*}{$90^\circ$}                 & Form $1$ (Eq.~\eqref{Eq:Form 1 Current}). \\
                            &               &            &                            &                            & True for all higher-order harmonics. \\
                            &               &            &                            &                            & Minima fixed at $\sim 45^\circ$. \\
\end{tabular}
\end{ruledtabular}
\end{table*}

\section{Number conservation in the relaxation time approximation for the Fermi liquid}\label{App:particle:conserving}
\begin{figure}[h!]
    \centering
    \includegraphics[width=1\linewidth]{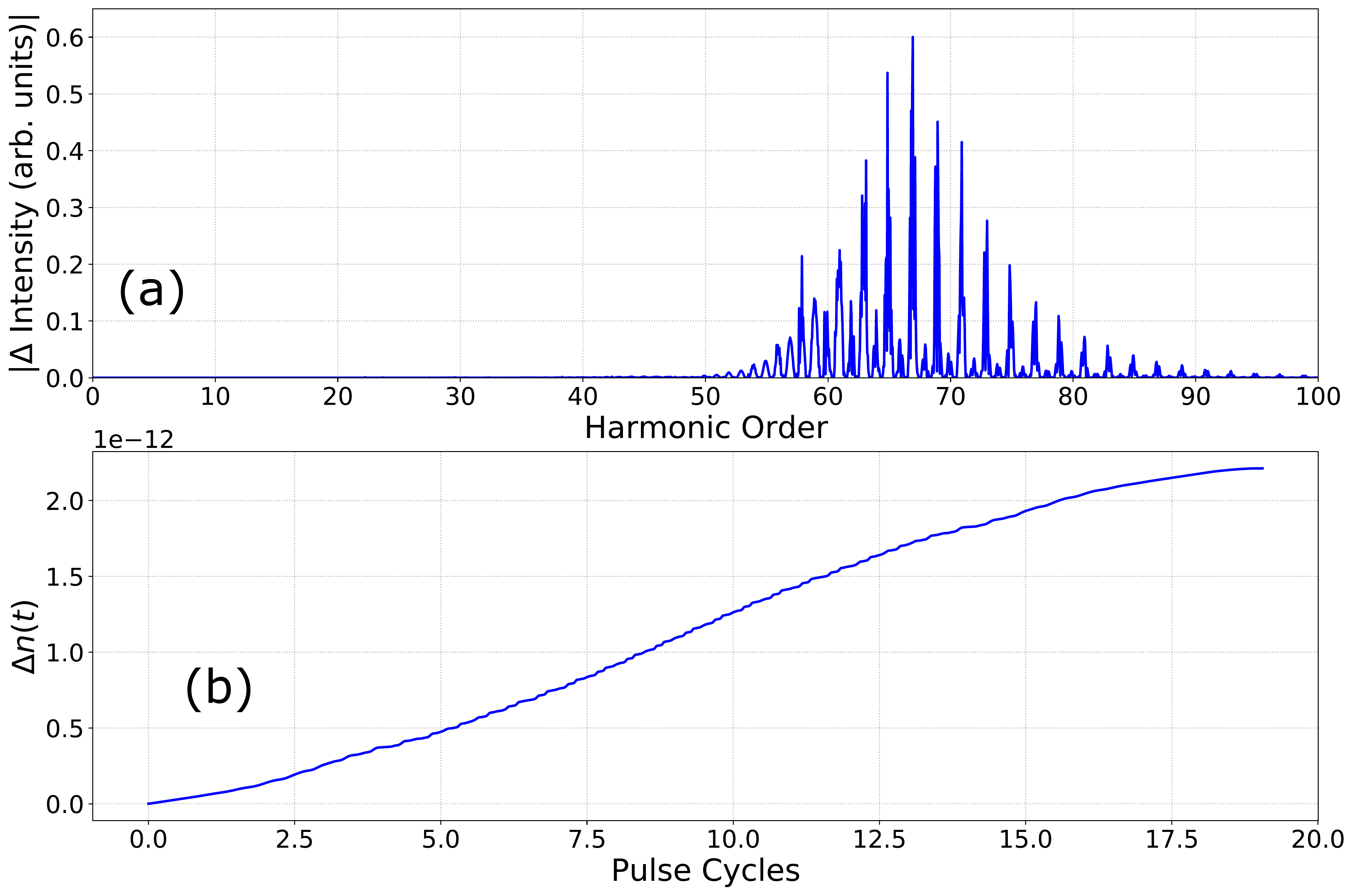}
    \caption{Panel (a) shows the absolute difference between the HHG intensities of the Fermi liquid model which used the computationally cheaper RTA, where the chemical potential remains constant but comes at the cost of particle number non-conservation, and a computationally more expensive RTA, where the chemical potential is updated to conserve particle number. Panel (b) shows the particle number drift for the particle conserving RTA which shows the particle number is conserved very well.}
    \label{fig:number conserving RTA}
\end{figure}

This work considers a particle number conserving Hamiltonian in Eq.~\eqref{Eq:Hamiltonian} however for some simple relaxation time approximations (RTA's), particle non-conservation occurs which is common among computationally cheap RTA's \cite{Iotti2017Wigner}. To prove that our results do not occur as a numerical artefact of this, we use a particle conserving RTA in which the chemical potential is adjusted at each step \cite{Etzkorn1982}. These result in the spectra, and change in the function $n$ as shown in Fig.~\ref{fig:number conserving RTA}.
In this particle conserving RTA, the function $n$ remains constant within machine precision and all features of the spectra remain proving our results are not numerical artefacts of a possible particle non-conservation RTA. Although the particle non-conserving RTA does agree well with the particle conserving model in Fig.~\ref{fig:number conserving RTA}, the former does begin to show more pronounced discrepancies as the electric field amplitude is increased.

\section{Integer Fermi gas cutoffs within the Fermi liquid multiplateau structure}
\label{App:FG cutoff integers}
As shown in Fig.~\ref{fig:fermi_high_field_column}~(a), each of the plateaus has a cutoff that is roughly located at an integer value of the Fermi gas cutoff. The main aim of this section is to explain this analytically, thereby using for the sake of simplicity a 1D model, that is equivalent to driving the Fermi liquid along is edges. We thus begin from the transport equation (Eq.~\eqref{transport equation}) and take into account that, due to the periodic nature of our system, one could expand $\rho(k,t)$, $\Gamma_k$ and $n_F\big(k+A(t)\big)$ in Fourier series with respect to $k$, that is,
\begin{equation}
    \begin{aligned}
    &\rho(k,t) 
        = \sum_m \rho_m(t) e^{imka},
    \quad
    \Gamma_k 
        = \sum_m \Gamma_m e^{imka},
    \\&
    \rho_{eq}(k,t)=n_F\big(k+A(t)\big) 
        = \sum_m n_m e^{im(k+A(t))a}.
    \end{aligned}
\end{equation}
Introducing these in the transport equation we then have
\begin{equation}
    \sum_m \pdv{\rho_m(t)}{t} e^{imka}
        = \sum_{m,l} \Gamma_m 
            \big[
                \rho_l(t) - n_l e^{il a A(t)}
            \big]e^{i(m+l) k a},
\end{equation}
and equating powers of in $ka$ at both sides of the equations, as they are linear independent, we arrive at
\begin{equation}\label{Eq:SM:tr:rho_q}
    \pdv{\rho_q(t)}{t}
        = \sum_l \Gamma_{q-l}
            \big[
                \rho_l(t) - n_l e^{il a A(t)}
            \big].
\end{equation}

Thus far, this is exact, no approximations have been made. At this point, we consider a perturbative expansion of each $\rho_q(t)$ with respect to $\gamma_0 \propto U^2$, which corresponds to the prefactor of $\Gamma_{q-l} = \gamma_0 \Tilde{\Gamma}_{q-l}$. For each $q$, we therefore write
\begin{equation}
    \rho_q(t)  
        = \rho_q^{(0)}(t)
            + \gamma_0 \rho_q^{(2)}(t) + \dots,
\end{equation}
where $\rho_q^{(1)}(t)=0$ as the order ($j$) of the contribution to a $\rho_q^{(j)}(t)$ is given by the power to which $U$ is raised to. When this form of $\rho_q(t)$ is introduced in Eq.~\eqref{Eq:SM:tr:rho_q}, it results in
\begin{equation}
    \begin{aligned}
    &\pdv{\rho_q^{(0)}(t)}{t}
        + \gamma_0\pdv{\rho_q^{(2)}(t)}{t}
    \\&\quad\quad
    = \sum_l \gamma_0\Tilde{\Gamma}_{q-l}    
        \big[
            \rho_q^{(0)}(t)
            + \gamma_0 \rho_q^{(2)}(t) + \dots
            - n_l e^{il a A(t)}
        \big].
    \end{aligned}
\end{equation}
Equating at both sides same orders in $\gamma_0$, we therefore arrive to the following set of recurrent equations for the different orders
\begin{align}
    &\pdv{\rho_q^{(0)}(t)}{t} = 0 
        \Rightarrow \rho_q^{(0)}(t) = \rho_q(t_0) = n_q 
    \\&\pdv{\rho_q^{(2)}(t)}{t}
        = \sum_l \gamma_0\Tilde{\Gamma}_{q-l}    
        \big[
            \rho_q^{(0)}(t)
            - n_l e^{il a A(t)}
        \big]\nonumber
        \\&\hspace{1cm}
        \Rightarrow
            \rho_q^{(2)}(t)
                = \sum_l \Gamma_{q-l}n_l
                    \int^t_{t_0}
                        \dd \tau
                            \big[
                                1-e^{ilaA(\tau)}
                            \big].
\end{align}
Considering for simplicity a monochromatic field assuming a monochromatic field we then arrive at
\begin{align}
        \rho_q^{(2)}(t)=\frac{2\pi}{\omega} n_{\text{cycles}} \sum_{l} \Gamma_{q-l} n_l \left(1 - \mathcal{J}_0\bigg(l\frac{E_0a}{\omega}\bigg)\right),
        \label{rho1}
\end{align}
when evaluated between $t_0 = 0$ and $t = 2\pi n_{\text{cycles}}/\omega$.
which can then be used to compute the higher perturbative-order contributions. Only 5 Fourier components contribute to the summation in Eq.~\eqref{rho1} so the sum may be evaluated to give
\begin{align}
\begin{split}
\rho_q^{(2)}\left(\frac{2\pi}{\omega} n_{\text{cycles}}\right) &= \frac{2\pi \gamma_0 t_h}{\omega} n_{\text{cycles}} \bigg[ 2\epsilon_F \bigg(n_{q-1}\bigg(1\\ 
&- \mathcal{J}_0\bigg((q-1)\frac{E_0a}{\omega}\bigg)\bigg) \\
&+ n_{q+1}\bigg(1 - \mathcal{J}_0\bigg((q+1)\frac{E_0a}{\omega}\bigg)\bigg)\bigg) \\
&+ t_h \bigg(n_{q-2}\bigg(1 - \mathcal{J}_0\bigg((q-2)\frac{E_0a}{\omega}\bigg)\bigg) \\
&+ n_{q+2}\bigg(1 - \mathcal{J}_0\bigg((q+2)\frac{E_0a}{\omega}\bigg)\bigg)\bigg)\bigg].
\end{split}
\label{eq:rho2}
\end{align}

For a one-dimensional tight-binding lattice with dispersion $\varepsilon(k) = -2t_h\cos(ka)$ and lattice constant $a$, the group velocity at shifted crystal momentum $k + A(t)$ is
\begin{equation}
v\big(k + A(t)\big)
= \frac{\partial \varepsilon\big(k + A(t)\big)}{\partial k}
= 2t_h a \sin\!\big((k + A(t))a\big).
\label{eq:1d_velocity}
\end{equation}
Writing $\sin\!\big((k + A(t))a\big)$ in exponential form gives
\begin{equation}
\sin\!\big((k + A(t))a\big)
= \frac{1}{2i}\left( e^{i(k + A(t))a} - e^{-i(k + A(t))a} \right).
\label{eq:sin_exp}
\end{equation}

Expanding the distribution function in Fourier harmonics with respect to $k$, $\rho(k,t) = \sum_q \rho_q(t) e^{iqka}$, and inserting Eq.~\eqref{eq:sin_exp} into the intraband current gives
\begin{align}
J_{\text{intra}}(t)
\propto& \sum_{k} \sum_{q} \rho_q(t)\, e^{iqka} \sin\!\big((k + A(t))a\big) \nonumber \\
=& \frac{1}{2i} \sum_{q} \rho_q(t) \bigg[
    e^{i a A(t)} \sum_{k} e^{i(q + 1)ka}
   \\
   &- e^{-i a A(t)} \sum_{k} e^{i(q - 1)ka}
\bigg].
\label{eq:J_pre_ksum}
\end{align}
Using the orthogonality relation $\sum_{k} e^{i(q \pm 1)ka} = N\,\delta_{q, \mp 1}$ (where $N$ is the number of lattice sites), the sum over $q$ collapses onto the two modes $q = -1$ and $q = +1$:
\begin{align}
J_{\text{intra}}(t)
&\propto \frac{N}{2i}\Big[ \rho_{-1}(t)\, e^{i a A(t)} - \rho_{+1}(t)\, e^{-i a A(t)} \Big] \nonumber \\
&\propto \rho_{-1}(t)\, e^{i a A(t)} - \rho_{+1}(t)\, e^{-i a A(t)}.
\label{eq:J_q_pm1}
\end{align}

Evaluating the distribution Fourier components at the end of the pulse $t_f = \frac{2\pi}{\omega} n_{\text{cycles}}$ for our second order contribution $\rho_q^{(2)}(t_f)$ from Eq.~\eqref{eq:rho2}, the two components are $\rho_{-1}^{(2)}(t_f)$ and $\rho_{+1}^{(2)}(t_f)$
\begin{align}
\rho_{-1}^{(2)}(t_f) = \frac{2\pi \gamma_0 t_h}{\omega} n_{\text{cycles}} \Bigg[
    2\varepsilon_F \bigg(
        n_{-2}\Big(1 - \mathcal{J}_0\!\Big(\!-\!2\frac{E_0 a}{\omega}\Big)\Big)& \\
         + n_{0}\Big(1 - \mathcal{J}_0\!\Big(0\Big)\Big)
    \bigg)
    + t_h \bigg(
        n_{-3}\Big(1 - \mathcal{J}_0\!\Big(\!-\!3\frac{E_0 a}{\omega}\Big)\Big)
        &\\+ n_{1}\Big(1 - \mathcal{J}_0\!\Big(\frac{E_0 a}{\omega}\Big)\Big)
    \bigg)
\Bigg],
\label{eq:rho_m1}
\end{align}
and
\begin{align}
\rho_{+1}^{(2)}&(t_f) = \frac{2\pi \gamma_0 t_h}{\omega} n_{\text{cycles}} \Bigg[
    2\varepsilon_F \bigg(
        n_{0}\Big(1 - \mathcal{J}_0\!\Big(0\Big)\Big) \nonumber \\
        &+ n_{2}\Big(1 - \mathcal{J}_0\!\Big(2\frac{E_0 a}{\omega}\Big)\Big)
    \bigg) 
    + t_h \bigg(
        n_{-1}\Big(1 - \mathcal{J}_0\!\Big(\!-\!\frac{E_0 a}{\omega}\Big)\Big)
        &\\&+ n_{3}\Big(1 - \mathcal{J}_0\!\Big(3\frac{E_0 a}{\omega}\Big)\Big)
    \bigg)
\Bigg].
\label{eq:rho_p1}
\end{align}
We use the property that $\mathcal{J}_0(0) = 1$, so the $n_0$ terms vanish, and $\mathcal{J}_0(-x) = \mathcal{J}_0(x)$. 

For a monochromatic vector potential $A(t) = \frac{E_0}{\omega}\sin(\omega t)$, we apply the Jacobi--Anger expansion to $e^{\pm i a A(t)}$:
\begin{align}
e^{\pm i a A(t)}
&= \exp\!\left(\pm i \frac{E_0 a}{\omega}\sin(\omega t)\right) \nonumber \\
&= \sum_{n=-\infty}^{\infty} \mathcal{J}_n\!\left(\pm \frac{E_0 a}{\omega}\right) e^{i n \omega t} \nonumber \\
&= \sum_{n=-\infty}^{\infty} (\pm 1)^n \mathcal{J}_n\!\left(\frac{E_0 a}{\omega}\right) e^{i n \omega t},
\label{eq:jacobi_anger_explicit}
\end{align}
where we used the property $\mathcal{J}_n(-z) = (-1)^n \mathcal{J}_n(z)$.

Substituting Eq.~\eqref{eq:jacobi_anger_explicit} into Eq.~\eqref{eq:J_q_pm1} as well as using the second order contribution $\rho^{(2)}_q(t_f)$ yields the current in terms of Bessel functions
\begin{align}
J_{\text{intra}}^{(2)}(t)
&\propto \rho_{-1}^{(2)}(t_f) \sum_{n=-\infty}^{\infty} \mathcal{J}_n\!\left(\frac{E_0 a}{\omega}\right) e^{i n \omega t} \nonumber \\
&\quad - \rho_{+1}^{(2)}(t_f) \sum_{n=-\infty}^{\infty} (-1)^n \mathcal{J}_n\!\left(\frac{E_0 a}{\omega}\right) e^{i n \omega t} \nonumber \\
&= \sum_{n=-\infty}^{\infty} \Big[ \rho_{-1}^{(2)}(t_f) - (-1)^n \rho_{+1}^{(2)}(t_f) \Big] \mathcal{J}_n\!\left(\frac{E_0 a}{\omega}\right) e^{i n \omega t}.
\label{eq:J_bessel_explicit}
\end{align}
In Eq.~\eqref{eq:J_bessel_explicit}, $\rho_{-1}^{(2)}(t_f)$ and $\rho_{+1}^{(2)}(t_f)$ are time-independent coefficients evaluated at $t_f = \frac{2\pi}{\omega} n_{\text{cycles}}$. Consequently, harmonic dependence $e^{i n \omega t}$ resides in $\mathcal{J}_n\!\left(\frac{E_0 a}{\omega}\right)$. Because $\mathcal{J}_n(z)$ is exponentially suppressed for $|n| > |z|$, the harmonic cutoff governed by Eq.~\eqref{eq:J_bessel_explicit} is
\begin{equation}
n_{\text{cutoff}} \approx \frac{E_0 a}{\omega} \equiv n_{\text{FG}}.
\label{eq:cutoff_single_nFG}
\end{equation}
The zeroth-order Bessel functions $\mathcal{J}_0\!\left((q \pm 1)\frac{E_0 a}{\omega}\right)$ and $\mathcal{J}_0\!\left((q \pm 2)\frac{E_0 a}{\omega}\right)$ inside Eqs.~\eqref{eq:rho_m1}--\eqref{eq:rho_p1} do not shift the frequency cutoff $n$; instead, they weight the contributions from Fourier modes $l = q \pm 1, q \pm 2$.

By contrast, to analytically obtain cutoffs beyond a single $n_{\text{FG}}$, one must retain the unintegrated time-dependent phase $e^{i l a A(\tau)}$ inside the $\tau$-integral of $\rho_{\pm 1}^{(2)}(t)$ prior to multiplying by $e^{\mp i a A(t)}$:
\begin{align}
e^{i l a A(\tau)} &= \sum_{m=-\infty}^{\infty} \mathcal{J}_m\!\left(\frac{l E_0 a}{\omega}\right) e^{i m \omega \tau}, \label{eq:JA_tau} \\
e^{\mp i a A(t)} &= \sum_{s=-\infty}^{\infty} (\mp 1)^s \mathcal{J}_s\!\left(\frac{E_0 a}{\omega}\right) e^{i s \omega t}. \label{eq:JA_t}
\end{align}
Integrating Eq.~\eqref{eq:JA_tau} over $\tau$ generates oscillating harmonics up to $|m|_{\max} \approx |l|\frac{E_0 a}{\omega}$, and multiplying by Eq.~\eqref{eq:JA_t} (with cutoff $|s|_{\max} \approx \frac{E_0 a}{\omega}$) convolves the two spectra into harmonics $n = m + s$ with cutoffs
\begin{equation}
n_{\text{cutoff}}(l) \approx \frac{|l| E_0 a}{\omega} + \frac{E_0 a}{\omega} = (|l| + 1)\frac{E_0 a}{\omega}.
\label{eq:cutoff_convolved}
\end{equation}
For $q = \pm 1$ and $\tilde{\Gamma}_{q-l}$ coupling modes up to $|q - l| \le 2$, the coupled indices satisfy $|l| \le 3$, spanning cutoffs up to $\approx 4 E_0 a / \omega$.

\section{Perturbative origin of the $U^{3j}$ scaling across plateaus in the Fermi liquid}
\label{App:U3 scaling}
To understand why successive HHG plateaus beyond the non-interacting Fermi-gas cutoff $n_{\mathrm{FG}}$ advance in increments of roughly $U^3$, we perform a perturbative expansion of the intraband transport equation. Within the RTA, the intraband distribution function $\rho(\mathbf{k}, t)$ evolves according to
\begin{equation}
\frac{\partial \rho(\mathbf{k}, t)}{\partial t} = -\Gamma_{\mathbf{k}+\mathbf{A}(t)}(U, T)\Big[ \rho(\mathbf{k}, t) - \rho_{\mathrm{eq}}\big(\varepsilon(\mathbf{k} + \mathbf{A}(t), t)\big) \Big],
\label{eq:boltzmann_vg}
\end{equation}
where the mean-field Hubbard single-particle energy is
\begin{equation}
\varepsilon(\mathbf{k} + \mathbf{A}(t), t) = \epsilon(\mathbf{k} + \mathbf{A}(t)) + Un,
\label{eq:mf_energy}
\end{equation}
with $\epsilon(\mathbf{k})$ denoting the bare tight-binding dispersion and
\begin{equation}
n = \int_{\mathrm{BZ}} \frac{d^2\mathbf{k}}{(2\pi)^2} \, \rho(\mathbf{k}, t).
\label{eq:density}
\end{equation}
as the instantaneous mean-field density. The instantaneous local equilibrium distribution is the Fermi-Dirac function,
\begin{equation}
\rho_{\mathrm{eq}}(\varepsilon) = \frac{1}{e^{\beta(\varepsilon)} + 1},
\label{eq:fermi_dirac}
\end{equation}
and the intraband current is given by
\begin{equation}
\mathbf{J}(t) = -\int_{\mathrm{BZ}} \frac{d^2\mathbf{k}}{(2\pi)^2} \, \mathbf{v}(\mathbf{k} + \mathbf{A}(t)) \, \rho(\mathbf{k}, t),
\label{eq:current}
\end{equation}
where $\mathbf{v}(\mathbf{k}) = \nabla_{\mathbf{k}}\epsilon(\mathbf{k})$ is the group velocity. Because quasiparticle collisions in the Fermi liquid enter at second order in the nearest neighbour interaction $U$ ($\propto |U|^2$)~\cite{Abrikosov:107441,CavigliaFermiLiquid}, the scattering rate may be defined as
\begin{equation}
\Gamma_{\mathbf{k}+\mathbf{A}(t)}(U, T) = U^2 \, \bar{\Gamma}(\mathbf{k} + \mathbf{A}(t), t),
\label{eq:gamma_factor}
\end{equation}
with
\begin{equation}
\bar{\Gamma}(\mathbf{k} + \mathbf{A}(t), t) = \tilde{\gamma}_0 \left[ \Big(\varepsilon(\mathbf{k} + \mathbf{A}(t), t)\Big)^2 + (\pi k_B T)^2 \right]
\label{eq:gamma_bar}
\end{equation}
and $\tilde{\gamma}_0=4$.~Equation~\eqref{eq:boltzmann_vg} may be solved by multiplying both sides by the integrating factor $\exp\big(\int_{t_0}^{t} d\tau\,\Gamma_{\mathbf{k}+\mathbf{A}(\tau)}(U, T)\big)$ and integrating from $t_0=0$, where $\rho(\mathbf{k}, 0) = \rho_0(\mathbf{k})$ to give
\begin{align}
\rho(\mathbf{k}, t) &= \rho_0(\mathbf{k}) \, \mathcal{D}_U(\mathbf{k}; t, 0) \nonumber \\
&\quad + \int_{0}^{t} dt' \, \Gamma(\mathbf{k}, t') \, \rho_{\mathrm{eq}}\big(\varepsilon(\mathbf{k} + \mathbf{A}(t'), t')\big) \, \mathcal{D}_U(\mathbf{k}; t, t'),
\label{eq:exact_integral}
\end{align}
where $\mathcal{D}_U(\mathbf{k}; t, t')$ is defined as
\begin{equation}
\mathcal{D}_U(\mathbf{k}; t, t') = \exp\left( -U^2 \int_{t'}^{t} d\tau \, \bar{\Gamma}(\mathbf{k} + \mathbf{A}(\tau), \tau) \right).
\label{eq:propagator}
\end{equation}
In the weak-coupling regime ($U/t_h \ll 1$), we expand every $U$-dependent quantity inside Eq.~\eqref{eq:exact_integral} in powers of $U$:
\begin{enumerate}
\item \textit{$\mathcal{D}_U(\mathbf{k}; t, t')$}: Expanding Eq.~\eqref{eq:propagator} gives
\begin{equation}
\mathcal{D}_U(\mathbf{k}; t, t') = 1 - U^2 \int_{t'}^{t} d\tau \, \bar{\Gamma}_0(\mathbf{k} + \mathbf{A}(\tau)) + \mathcal{O}(U^3),
\label{eq:exp_prop}
\end{equation}
where $\bar{\Gamma}_0(\mathbf{k} + \mathbf{A}(\tau))$ denotes Eq.~\eqref{eq:gamma_bar} evaluated at $U = 0$.

\item \textit{Equilibrium distribution:} Expanding Eq.~\eqref{eq:fermi_dirac} around $\epsilon(\mathbf{k} + \mathbf{A}(t'))$ to first order in the mean-field shift $U n$ yields
\begin{align}
\rho_{\mathrm{eq}}\big(\epsilon(\mathbf{k} + \mathbf{A}(t')) + U n\big) &= \rho_{\mathrm{eq}}\big(\epsilon(\mathbf{k} + \mathbf{A}(t'))\big) \nonumber \\
&+ U \, n \, \rho_{\mathrm{eq}}'\big(\epsilon(\mathbf{k} + \mathbf{A}(t'))\big) + \mathcal{O}(U^2),
\label{eq:exp_feq}
\end{align}
where $\rho_{\mathrm{eq}}'(\varepsilon) \equiv \partial_\varepsilon \rho_{\mathrm{eq}}(\varepsilon) = -\beta \rho_{\mathrm{eq}}(\varepsilon)[1 - \rho_{\mathrm{eq}}(\varepsilon)]$ and $\beta$ the inverse temperature.

\item \textit{Scattering rate:} Expanding Eq.~\eqref{eq:gamma_bar} in $U n$ and multiplying by the prefactor $U^2$ in Eq.~\eqref{eq:gamma_factor} gives
\begin{align}
\Gamma(\mathbf{k}, t') = U^2 \bar{\Gamma}_0(\mathbf{k} + \mathbf{A}(t')) + U^3 n \bar{\Gamma}_0'(\mathbf{k} + \mathbf{A}(t')) + \mathcal{O}(U^4),
\label{eq:exp_gamma}
\end{align}
where $\bar{\Gamma}_0'(\varepsilon) \equiv \partial_\varepsilon \bar{\Gamma}_0(\varepsilon) = 2\tilde{\gamma}_0(\varepsilon)$.
\end{enumerate}

Multiplying Eqs.~\eqref{eq:exp_gamma} and \eqref{eq:exp_feq} as in Eq.~\eqref{eq:exact_integral} produces
\begin{align}
\Gamma(\mathbf{k}, t') \rho_{\mathrm{eq}}&\big(\varepsilon(\mathbf{k} + \mathbf{A}(t'), t')\big) = U^2 \bar{\Gamma}_0(\mathbf{k} + \mathbf{A}(t')) \\
&\times\rho_{\mathrm{eq}}\big(\epsilon(\mathbf{k} + \mathbf{A}(t'))\big) \nonumber \\
&\quad + U^3 \, n \, \mathcal{K}_0(\mathbf{k} + \mathbf{A}(t')) + \mathcal{O}(U^4),
\label{eq:source_expansion}
\end{align}
where we define
\begin{align}
\mathcal{K}_0(\mathbf{k} + \mathbf{A}(t')) &\equiv \bar{\Gamma}_0(\mathbf{k} + \mathbf{A}(t')) \rho_{\mathrm{eq}}'\big(\epsilon(\mathbf{k} + \mathbf{A}(t'))\big) \nonumber \\
&\quad + \bar{\Gamma}_0'(\mathbf{k} + \mathbf{A}(t')) \rho_{\mathrm{eq}}\big(\epsilon(\mathbf{k} + \mathbf{A}(t'))\big).
\label{eq:kernel_k0}
\end{align}
Substituting Eqs.~\eqref{eq:exp_prop} and \eqref{eq:source_expansion} into Eq.~\eqref{eq:exact_integral} yields the order-by-order expansion of the distribution function, $\rho(\mathbf{k}, t) = \sum_{m=0}^{\infty} U^m \rho^{(m)}(\mathbf{k}, t)$:
\begin{align}
\rho^{(0)}(\mathbf{k}, t) &= \rho_0(\mathbf{k}), \label{eq:f0} \\
\rho^{(1)}(\mathbf{k}, t) &= 0, \label{eq:f1} \\
\rho^{(2)}(\mathbf{k}, t) &= -\rho_0(\mathbf{k}) \int_{0}^{t} d\tau \, \bar{\Gamma}_0(\mathbf{k} + \mathbf{A}(\tau)) \nonumber \\
&\quad + \int_{0}^{t} dt' \, \bar{\Gamma}_0(\mathbf{k} + \mathbf{A}(t')) \rho_{\mathrm{eq}}\big(\epsilon(\mathbf{k} + \mathbf{A}(t'))\big), \label{eq:f2} \\
\rho^{(3)}(\mathbf{k}, t) &= \int_{0}^{t} dt' \, n \, \mathcal{K}_0(\mathbf{k} + \mathbf{A}(t')). \label{eq:f3}
\end{align}
To connect Eqs.~\eqref{eq:f0}--\eqref{eq:f3} to the multi-plateau structure with cutoffs at integer values of  $n_{\mathrm{FG}}$~[Fig.~\ref{fig:fermi_high_field_column}~(a)], we analyse the harmonic structure of each perturbative order in frequency space.~Let $\mathcal{S}[g]$ denote the maximum harmonic order (in units of the fundamental driving frequency $\omega$) present in the Fourier expansion of a periodic signal $g(t) = \sum_{n=-N}^{N} \tilde{g}_n e^{-in\omega t}$, so that $\mathcal{S}[g] = N$. For any two periodic functions $g_1(t)$ and $g_2(t)$ with cutoffs $N_1$ and $N_2$, their time-domain product obeys
\begin{equation}
g_1(t) g_2(t) = \sum_{n = -(N_1 + N_2)}^{N_1 + N_2} \left( \sum_{n_1 + n_2 = n} \tilde{g}_{1, n_1} \tilde{g}_{2, n_2} \right) e^{-in\omega t},
\label{eq:conv_rule}
\end{equation}
which establishes the additive harmonic cutoff rule:
\begin{equation}
\mathcal{S}[g_1 \cdot g_2] = \mathcal{S}[g_1] + \mathcal{S}[g_2].
\label{eq:cutoff_addition}
\end{equation}
\subsection{Termination of $\mathcal{O}(U^0)$ and $\mathcal{O}(U^2)$ at $n_{\mathrm{FG}}$}
At zeroth order, $\rho^{(0)}(\mathbf{k}, t) = \rho_0(\mathbf{k})$ is time-independent so $\mathcal{S}[f^{(0)}] = 0$. Inserting $f^{(0)}$ into Eq.~\eqref{eq:current} gives
\begin{equation}
\mathbf{J}^{(0)}(t) = -\int_{\mathrm{BZ}} \frac{d^2\mathbf{k}}{(2\pi)^d} \, \mathbf{v}(\mathbf{k} + \mathbf{A}(t)) \, \rho_0(\mathbf{k}),
\label{eq:J0}
\end{equation}
whose harmonic cutoff defines the non-interacting Fermi gas cutoff:
\begin{equation}
\mathcal{S}[\mathbf{J}^{(0)}] = \mathcal{S}[\mathbf{v}(\mathbf{k} + \mathbf{A}(t))] \equiv n_{\mathrm{FG}}.
\label{eq:nFG_def}
\end{equation}
Note that any single-argument periodic function of $\mathbf{k} + \mathbf{A}(t)$, such as $\bar{\Gamma}_0(\mathbf{k} + \mathbf{A}(t))$, $\rho_{\mathrm{eq}}(\epsilon(\mathbf{k} + \mathbf{A}(t)))$, and $\mathcal{K}_0(\mathbf{k} + \mathbf{A}(t))$, is governed by the same Bloch-excursion bandwidth as $\mathbf{v}(\mathbf{k} + \mathbf{A}(t))$ so
\begin{equation}
\mathcal{S}[\bar{\Gamma}_0] = \mathcal{S}[\rho_{\mathrm{eq}}] = \mathcal{S}[\mathcal{K}_0] = n_{\mathrm{FG}}.
\label{eq:single_arg_cutoff}
\end{equation}
At order $\mathcal{O}(U^2)$, Eq.~\eqref{eq:f2} contains only integrals over $\bar{\Gamma}_0(\mathbf{k} + \mathbf{A}(\tau))$ and $\bar{\Gamma}_0(\mathbf{k} + \mathbf{A}(t')) \rho_{\mathrm{eq}}(\epsilon(\mathbf{k} + \mathbf{A}(t')))$ evaluated inside the same single-trajectory momentum integral. The first term in Eq.~\eqref{eq:f2}, using the rule in Eq.~\eqref{eq:cutoff_addition} produces a cutoff in $n_{\text{FG}}$ and the second term produces a cutoff in $2n_{\text{FG}}$.

\subsection{Generation of the $2n_{\mathrm{FG}}$ plateau at order $\mathcal{O}(U^3)$}
In Eq.~\eqref{eq:f3}, the mean-field density $n$ multiplies $\mathcal{K}_0(\mathbf{k} + \mathbf{A}(t'))$. Because $n$ oscillates with harmonics up to the Fermi-gas cutoff $\mathcal{S}[n] = n_{\mathrm{FG}}$, applying Eq.~\eqref{eq:cutoff_addition} to Eq.~\eqref{eq:f3} gives
\begin{equation}
\mathcal{S}[f^{(3)}] = \mathcal{S}[n] + \mathcal{S}[\mathcal{K}_0] = n_{\mathrm{FG}} + n_{\mathrm{FG}} = 2n_{\mathrm{FG}}.
\label{eq:S_f3}
\end{equation}
Consequently, the $\mathcal{O}(U^3)$ contribution to the current,
\begin{equation}
\mathbf{J}^{(3)}(t) = -U^3 \int_{\mathrm{BZ}} \frac{d^2\mathbf{k}}{(2\pi)^d} \, \mathbf{v}(\mathbf{k} + \mathbf{A}(t)) \, f^{(3)}(\mathbf{k}, t),
\label{eq:J3}
\end{equation}
extends the harmonic spectrum across the second plateau $(n_{\mathrm{FG}}, 2n_{\mathrm{FG}}]$ with a leading current amplitude scaling strictly as $U^3$ (one factor of $U$ from the mean-field shift $U n$ in Eq.~\eqref{eq:exp_feq} and two factors of $U$ from the Fermi-liquid scattering rate $\Gamma \propto U^2$ in Eq.~\eqref{eq:exp_gamma}).

\subsection{Recursive induction to the $(r+1)n_{\mathrm{FG}}$ plateau}
Inserting the distribution $U^3 f^{(3)}(\mathbf{k}, t)$ back into the self-consistent density Eq.~\eqref{eq:density} produces an interaction-induced density harmonic component
\begin{equation}
\delta n^{(3)}(t) = U^3 \int_{\mathrm{BZ}} \frac{d^2\mathbf{k}}{(2\pi)^d} \, f^{(3)}(\mathbf{k}, t) \propto U^3,
\label{eq:dn3}
\end{equation}
which carries harmonics up to $\mathcal{S}[\delta n^{(3)}] = 2n_{\mathrm{FG}}$. Substituting $\delta n^{(3)}(t')$ back into Eq.~\eqref{eq:f3} generates the next-order distribution correction:
\begin{align}
U^6 f^{(6)}(\mathbf{k}, t) &= U^3 \int_{0}^{t} dt' \, \delta n^{(3)}(t') \, \mathcal{K}_0(\mathbf{k} + \mathbf{A}(t')) \\
&\propto U^3 \cdot U^3 = U^6,
\label{eq:f6}
\end{align}
whose harmonic cutoff advances to
\begin{equation}
\mathcal{S}[f^{(6)}] = \mathcal{S}[\delta n^{(3)}] + \mathcal{S}[\mathcal{K}_0] = 2n_{\mathrm{FG}} + n_{\mathrm{FG}} = 3n_{\mathrm{FG}}.
\label{eq:S_f6}
\end{equation}
By induction over $r$ recursive iterations ($r = 1, 2, 3, \dots$), the $r$-th interaction-assisted plateaus terminate at harmonic order
\begin{equation}
n_{\mathrm{cutoff}}^{(r)} = (r + 1)n_{\mathrm{FG}},
\label{eq:cutoff_induction}
\end{equation}
with a leading current amplitude scaling as
\begin{equation}
\mathbf{J}^{(3r)}(\omega) \propto \big(U^3\big)^r = U^{3r}, \qquad (j = 3).
\label{eq:amplitude_scaling}
\end{equation}

\subsection{Effective non-integer exponents in the measured intensity}
Finally, the numerically extracted harmonic intensity $I(\omega) \propto |\mathbf{J}(\omega)|^2$ combines the polynomial amplitude hierarchy $U^{3r}$ with the exponential RTA damping factor $\mathcal{D}_U \sim \exp(-c_{\mathrm{damp}} U^2)$ from Eq.~\eqref{eq:propagator} as well as higher-order subleading corrections ($\mathcal{O}(U^{3r+2}), \mathcal{O}(U^{3r+3}), \dots$)
\begin{equation}
I_{(r+1)n_{\mathrm{FG}}}(U) \propto \left| \sum_{s \ge r} a_{r,s} \, U^{3s} \, e^{-c_{r,s} U^2} \right|^2,
\label{eq:intensity_fit}
\end{equation}
where
\begin{align}
\begin{split}
    a_{r,s}&=\int_{0}^{\frac{2\pi}{\omega} n_{\mathrm{cycles}}} \frac{dt}{\frac{2\pi}{\omega} n_{\mathrm{cycles}}}\, e^{i\omega_r t} \Bigg[ -\int_{\mathrm{BZ}} \frac{d^2\mathbf{k}}{(2\pi)^2}\\
    &\qquad\qquad\qquad\qquad\times\mathbf{v}_0(\mathbf{k} + \mathbf{A}(t))\, f^{(3s)}(\mathbf{k}, t) \Bigg],
    \label{eq:a_rs}
\end{split}
\\
    &\qquad c_{r,s}\sim \frac{1}{U^2}\left\langle \int_{t'}^{t} d\tau \, \Gamma_0(\mathbf{k} - \mathbf{A}(\tau)) \right\rangle_{\omega_r, s}.
    \label{eq:c_rs}
\end{align}Over a finite weak-coupling fitting interval $U/t_h \in [0.004, 0.022]$ as in Fig.~\ref{fig:fermi_high_field_column}, interference between the dominant $U^{3r}$ term, its self-squared $U^{6r}$ contribution, and the exponential damping $e^{-2c_{r,s}U^2}$ bends the log-log curve, yielding effective non-integer power-law exponents rather than exact integer multiples of $j=3$.

\section{Harmonic span of perturbative orders of the distribution function}
\label{App:which rho where}
\subsection{Differential equations for $\rho^{(m)}_q(t)$}
To determine which perturbative order in the Hubbard interaction $U$ populates each HHG plateau $r\, n_{\mathrm{FG}}$ (spanning harmonic orders $(r-1)n_{\mathrm{FG}} < n \le r\, n_{\mathrm{FG}}$, where $n_{\mathrm{FG}} \equiv E_0 a/\omega$ is the non-interacting Fermi-gas cutoff), we expand the Fourier components of the distribution function strictly in powers of $U$:
\begin{equation}
\rho_q(t) = \sum_{m=0}^{\infty} U^m \rho_q^{(m)}(t).
\label{eq:rho_U_expansion}
\end{equation}

In the one-dimensional Fourier representation $\rho(k,t) = \sum_q \rho_q(t) e^{iqka}$, the instantaneous mean-field energy is $\varepsilon(k+A(t), t) = \epsilon(k+A(t)) + U\, n$, where $n$ denotes the self-consistent mean-field density. Expanding the shifted equilibrium Fermi--Dirac distribution in Fourier space and Taylor-expanding its coefficients in powers of the mean-field shift $U\, n$ gives
\begin{align}
&n_F\Big(\epsilon(k+A(t)) + U\, n\Big) = \sum_{l} n_l\big(U\, n\big) e^{il(k+A(t))a},
\label{eq:nF_fourier_mf} \\
&n_l\big(U\, n\big) = n_l^{(0)} + U\, n\, n_l^{(1)} + \frac{1}{2}U^2\, n^2\, n_l^{(2)} + \cdots,
\label{eq:nl_taylor}
\end{align}
where $n_l^{(s)} \equiv \left.\partial_\mu^s n_l(\mu)\right|_{U=0}$. Similarly, because the Fermi-liquid RTA scattering rate originates from second-order two-body collisions ($\propto U^2$), its Fourier components expand as
\begin{equation}
\Gamma_{q-l}(t) = U^2 \bar{\Gamma}_{q-l}\big(U\, n\big) = U^2 \bar{\Gamma}_{q-l}^{(0)} + U^3\, n\, \bar{\Gamma}_{q-l}^{(1)} + \cdots.
\label{eq:Gamma_ql_expansion}
\end{equation}

Substituting Eqs.~\eqref{eq:rho_U_expansion}--\eqref{eq:Gamma_ql_expansion} into the exact Fourier-space transport equation,
\begin{equation}
\frac{\partial \rho_q(t)}{\partial t} = \sum_l \Gamma_{q-l}(t)\Big[ \rho_l(t) - n_l\big(U\, n\big) e^{ilaA(t)} \Big],
\label{eq:fourier_eom_U}
\end{equation}
and matching powers of $U^m$ yields the hierarchy of equations for $\rho_q^{(m)}(t)$
\begin{align}
\mathcal{O}(U^0): \quad & \frac{\partial \rho_q^{(0)}(t)}{\partial t} = 0 \implies \rho_q^{(0)}(t) = n_q^{(0)}, \label{eq:order_U0} \\
\mathcal{O}(U^1): \quad & \frac{\partial \rho_q^{(1)}(t)}{\partial t} = 0 \implies \rho_q^{(1)}(t) = 0, \label{eq:order_U1} \\
\mathcal{O}(U^2): \quad & \frac{\partial \rho_q^{(2)}(t)}{\partial t} = \sum_l \bar{\Gamma}_{q-l}^{(0)} n_l^{(0)} \big(1 - e^{ilaA(t)}\big), \label{eq:order_U2} \\
\mathcal{O}(U^3): \quad & \frac{\partial \rho_q^{(3)}(t)}{\partial t} = -\sum_l \mathcal{M}_{q-l,l}^{(1)}\, n^{(0)}\, e^{ilaA(t)} \nonumber \\
&\qquad\qquad\quad + \sum_l \bar{\Gamma}_{q-l}^{(1)}\, n^{(0)}\, n_l^{(0)}, \label{eq:order_U3}
\end{align}
where $\mathcal{M}_{q-l,l}^{(1)} \equiv \bar{\Gamma}_{q-l}^{(0)} n_l^{(1)} + \bar{\Gamma}_{q-l}^{(1)} n_l^{(0)}$ and $n^{(0)}$ is the zeroth-order density modulation. For general order $m \ge 3$, we have
\begin{align}
\frac{\partial \rho_q^{(m)}(t)}{\partial t} &= \sum_l \bar{\Gamma}_{q-l}^{(0)} \rho_l^{(m-2)}(t) \nonumber \\
&\quad - \sum_{s=0}^{m-2} \sum_l \mathcal{C}_{q-l,l}^{(s)}\, ^{(m-2-s)}n^s, e^{ilaA(t)} \nonumber \\
&\quad + \text{(non-oscillating / lower-order terms)},
\label{eq:order_Um_general}
\end{align}
where $^{(k)}n^s$ denotes the $\mathcal{O}(U^k)$ component of $n^s$ and $\mathcal{C}_{q-l,l}^{(s)}$ collects the expansion coefficients of $\bar{\Gamma}_{q-l} n_l$.

\subsection{Harmonic bandwidths and the plateau selection law}

For a monochromatic drive $A(t) = \frac{E_0}{\omega}\sin(\omega t)$, the Jacobi--Anger expansion,
\begin{equation}
e^{i l a A(t)} = \sum_{s=-\infty}^{\infty} \mathcal{J}_s\!\left(\frac{l E_0 a}{\omega}\right) e^{is\omega t},
\label{eq:JA_l}
\end{equation}
shows the existence of a maximum harmonic order before an exponential drop off in intensity which is set by the Bessel cutoff $|s|_{\max} \approx |l|\frac{E_0 a}{\omega} = |l|\, n_{\mathrm{FG}}$.
There are two mechanisms which advance the reachable harmonic cutoff with increasing order $m$:

\begin{enumerate}
\item \textit{Static-bath RTA ($\Delta m = 2$):} Each pure RTA step $\bar{\Gamma}_{q-l}^{(0)}$ increases the interaction power by $\Delta m = 2$ and couples mode $q$ to $l \in [q - \Delta q, q + \Delta q]$ (with $\Delta q = 2$ for nearest-neighbor tight binding). Starting from $q = \pm 1$ in the current $J_{\mathrm{intra}}(t) \propto \rho_{-1}(t)e^{iaA(t)} - \rho_{+1}(t)e^{-iaA(t)}$, a sequence of $k$ pure RTA steps ($m = 2k$) reaches $|l|_{\max}(2k) = 1 + 2k$ and, upon multiplying $\rho_{\pm 1}^{(2k)}(t)$ by $e^{\mp iaA(t)}$ ($\mathcal{S} = n_{\mathrm{FG}}$), yields a static-bath tail cutoff of
\begin{align}
n_{\max}^{\mathrm{RTA}}(2k) &= \big(|l|_{\max}(2k) + 1\big)n_{\mathrm{FG}}\\
&= (m + 2)n_{\mathrm{FG}}.
\label{eq:rta_tail_cutoff}
\end{align}
Because $n_l^{(0)}$ decays rapidly with $|l|$ for smooth Fermi occupations, this channel forms a decaying tail rather than sharp plateaus.

\item \textit{Mean-field $\times$ RTA ($\Delta m = 3$ per plateau):} In Eq.~\eqref{eq:order_Um_general}, the self-consistent density modulation $n$ carries the full oscillating spectrum of the preceding orders and multiplies $e^{ilaA(t)}$ ($\mathcal{S} = |l|n_{\mathrm{FG}}$). Each recursive loop through the combined mean-field ($\mathcal{O}(U^1)$) and RTA ($\mathcal{O}(U^2)$) vertex increments the interaction power by $\Delta m = 3$ and adds $+1\, n_{\mathrm{FG}}$ to the cutoff:
\begin{equation}
\mathcal{S}\big[\rho_q^{(3(r-1))}\big] = r\, n_{\mathrm{FG}}, \qquad r = 1, 2, 3, \dots.
\label{eq:plateau_order_law}
\end{equation}
\end{enumerate}

Inverting Eq.~\eqref{eq:plateau_order_law} gives the plateau selection rule that the leading perturbative order $\rho_q^{(m)}(t)$ that generates the $r$-th plateau edge $r\, n_{\mathrm{FG}}$ is
\begin{align}
&m_{\mathrm{lead}}(r) = 3(r - 1)
\end{align}
or equivalently
\begin{align}
&r_{\max}(m) = 1 + \left\lfloor \frac{m}{3} \right\rfloor.
\label{eq:selection_rule}
\end{align}

\end{document}